%% file: main.tex
\ifdefined\pdfminorversion\pdfminorversion=7\fi
\documentclass[acmsmall,nonacm]{acmart}

\usepackage{booktabs}
\usepackage{tabularx}
\usepackage{longtable}
\usepackage{multirow}
\usepackage{array}
\usepackage{makecell}
\usepackage{amsmath}
\usepackage{placeins}
\usepackage{flafter}
\usepackage{float} %
\usepackage{graphicx}
\usepackage{tikz}
\usetikzlibrary{positioning,arrows.meta,calc}
\usepackage{xcolor}
\usepackage{url}
\usepackage[htt]{hyphenat}

\newcommand{\Dtwo}{\textup{D2}}
\newcommand{\micro}{\ensuremath{\text{\textmu}}}

\acmDOI{}
\ifdefined\pdfinfoomitdate\pdfinfoomitdate=1\fi
\ifdefined\pdftrailerid\pdftrailerid{}\fi
\ifdefined\pdfsuppressptexinfo\pdfsuppressptexinfo=15\fi

\begin{document}

\title[Testing Compiler--Library Hand-offs]{Testing Compiler--Library Hand-offs: Bias Fusion in TorchInductor with a Two-Sided Replay Guard}

\input{sections/paper_byline}

\begin{abstract}
\input{sections/00_abstract}
\end{abstract}



\maketitle
\renewcommand{\shortauthors}{Liao et al.}

\input{sections/01_introduction}
\FloatBarrier
\input{sections/02_background}
\input{sections/03_method}
\FloatBarrier
\input{sections/04_rq1_library}
\FloatBarrier
\input{sections/05_rq2_scope}
\FloatBarrier
\input{sections/06_rq3_guard}
\FloatBarrier
\input{sections/065_domestic}
\FloatBarrier
\input{sections/08_threats}
\input{sections/09_related}
\input{sections/10_conclusion}

\FloatBarrier
\bibliographystyle{ACM-Reference-Format}
\bibliography{references}

\appendix
\input{sections/nvidia_h200_slices}

\input{sections/nvidia_inventory_appendix}
\input{sections/nvidia_arch_geometry_appendix}
\input{sections/domestic_appendix}
\input{sections/07_origin_screening}
\input{sections/appendix_additional_controls}
\FloatBarrier
\input{sections/appendix_cell_records}
\FloatBarrier

\end{document}

%% file: sections/paper_byline.tex
\author{Hanyu Liao}
\affiliation{%
  \institution{Zhejiang University}
  \city{Hangzhou}
  \country{China}
}
\author{Ziquan Guo}
\affiliation{%
  \institution{Zhejiang University}
  \city{Hangzhou}
  \country{China}
}
\author{Hua Zhou}
\authornote{Corresponding author.}
\affiliation{%
  \institution{Zhejiang University}
  \city{Hangzhou}
  \country{China}
}

%% file: sections/00_abstract.tex
A two-sided replay guard chooses where TorchInductor places a bias addition: in a vendor matrix-multiply call or in compiler-generated code. After both programs pass numerical checks, the guard replays the library calls and Triton launches that differ and switches away from the default only when the measured advantage exceeds variation in a default-against-default control.

Folding ALBERT's bias additions removed 37 generated launches per step on each of 34 rented NVIDIA GPU variants, yet 28 ran the original program faster. On one RTX~5070~Ti, changing the cuBLAS release widened the measured fusion penalty from 1.7\% to 4.0\% despite matching path-normalized compiler wrappers. Forcing a split at sites Inductor kept fused won 17 of 24 batch-1 comparisons under cuBLAS and none of 24 under cuBLASLt.

On the same RTX~5070~Ti, whole-step timing established a winner in 36 of 86 comparisons. Including fallback, the fixed guard chose 35 of those winners, compared with 20 for library-only replay. Excluding 10 comparisons touched by earlier runs left 33 measured winners; the corresponding counts were 32 and 19. Summing separate library and Triton replays gave the same program choices as joint replay on all 36 resolved comparisons.

%% file: sections/01_introduction.tex
\section{Introduction}
\label{sec:introduction}

\begin{figure}[tp]
\centering\includegraphics[width=\linewidth]{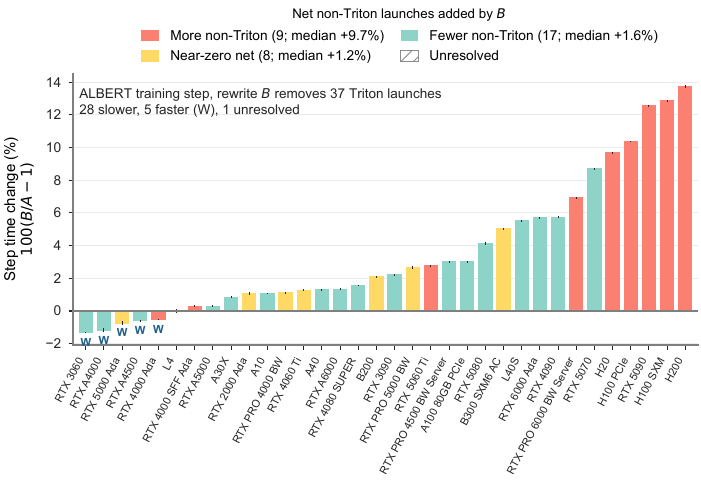}
\caption{ALBERT step-time changes on 34 NVIDIA GPU variants (95\% whole-block bootstrap intervals~\cite{efron1979}; W marks a rewrite win).}
\Description{All 34 board variants are shown. Generated kernel launches fell from 182 to 145 on every board, while most bars lie above zero, meaning a slower step. The independent local reference, standalone GB10 and excluded historical batches are not in this figure.}
\label{fig:rental-albert}
\end{figure}

A rewrite developed for this study and applied in TorchInductor's post-grad pass (\Dtwo{}) removed 37 generated kernel launches from an ALBERT training step on each of 34 rented NVIDIA GPUs. The step ran slower on 28 of those boards, faster on five, and remained unresolved on one (Fig.~\ref{fig:rental-albert}). All 37 bias additions had moved into the vendor library.

The proposed two-sided replay guard times only the library calls and compiler-generated launches that differ between programs. A switch is recommended only when the candidate's advantage clears a same-program control. Whole-step timing checks that recommendation independently.
\begin{itemize}
\item \textbf{RQ1:} If the generated wrappers match, can changing the matrix library change the cost of the same rewrite?
\item \textbf{RQ2:} When does splitting a bias addition back out of the library beat TorchInductor's native decision?
\item \textbf{RQ3:} Does the guard select the faster complete program more often than a replay of the changed library calls alone?
\end{itemize}

On one RTX~5070~Ti, changing cuBLAS widened ALBERT's fusion penalty from 1.7\% to 4.0\%. Reversing the rewrite won under one backend and had no resolved win under the other.

The two probes tied on the 14 resolved held-out cases, whose outcomes were known before the rule was frozen. In the prospective run, 36 of 86 comparisons resolved. The probes disagreed on 15 choices; counting the Triton work selected the winner in all 15. The contributions are:
\begin{itemize}
\item A replay-based decision procedure for a numerically checked program pair: subtract common operations by count, time the unmatched work on both sides of the library boundary, and switch only on a resolved replay advantage.
\item A whole-step reference with a same-program control and two capture orders for the local native-pass survey.
\item Evidence separating hardware coverage from method validation: 34 rented NVIDIA variants expose the ALBERT slowdown; controlled library changes test its scope; prospective comparisons on one RTX~5070~Ti test program selection. On a Hygon DCU a backend switch also reversed ALBERT's winner.
\end{itemize}

%% file: sections/02_background.tex
\section{Testing Bias Placement: Interventions and Replay}
\label{sec:method}\label{sec:background}

For a matrix product with row-broadcast bias, $Y=XW+b$, TorchInductor~\cite{pytorch2_2024} can emit \texttt{mm} and add the bias in generated Triton code~\cite{triton2019}, or pass the bias to a vendor \texttt{addmm} call; Fig.~\ref{fig:dispatch-paths}(a) shows both forms for ALBERT. The \texttt{addmm} graph form is termed fused, even though the library may expand it into multiple device kernels; in the split form, the generated bias addition can instead fuse into a downstream pointwise kernel.

$A$ always denotes the default program and $B$ the candidate. Both \Dtwo{} variants start from the same linear-layer rewrite: a product, reshape, and bias addition. Stock lowering leaves the operations separate; enabling the matching rule folds them into \texttt{addmm}. \Dtwo{} was developed for this study and installed as Inductor's \texttt{post\_grad\_custom\_pre\_pass} without editing PyTorch. It matches an FX pattern \texttt{mm} $\to$ a chain of shape-only views or reshapes $\to$ \texttt{add} with a row or scalar bias, for dense FP32 operands without transposition beyond a plain 2-D transpose, and rewrites it as \texttt{addmm} followed by the same reshape. The pre-pass runs before Inductor's post-grad pattern passes, so the \texttt{addmm} calls it creates are still subject to \texttt{should\_prefer\_unfused\_addmm}, which splits a call only if all its users are pointwise. In ALBERT's compiled $B$ all 37 calls stayed fused. In the native-pass experiment, only the pointwise-user condition is relaxed in \texttt{should\_prefer\_unfused\_addmm}. Dtype, device and bias-eligibility checks remain in force. All affected sites flip together, so each run compares two complete programs. In \Dtwo{}, $B$ moves the bias into the vendor call; in the native-pass study, $B$ moves it back out.

%% file: sections/03_method.tex
\subsection{Whole-Step Reference}
\label{sec:method-timing}

The native-pass survey used randomly initialized FP32 training models and synthetic inputs on one RTX~5070~Ti. Programs $A$ and $B$ received the same inputs and state, verified by digest. Outputs and parameter gradients from both programs were checked against eager execution and against each other (relative tolerance $10^{-4}$, absolute tolerance $10^{-5}$); a gradient missing on only one side also fails. Dropout was disabled and batch-normalization modules set to evaluation mode. Each step cleared gradients and backpropagated the mean squared output without an optimizer update. Table~\ref{tab:stack} lists the local software stack; the virtual environments for the three cuBLAS releases differ only in the \texttt{nvidia-cublas} wheel.

\begin{table}[tbp]
\centering\small
\caption{Local software stack and compiler settings (RTX~5070~Ti, compute capability 12.0, WSL2). Versions are read from each run's recorded environment.}
\label{tab:stack}
\begin{tabularx}{\linewidth}{@{}l>{\raggedright\arraybackslash}X@{}}\toprule
Component & Version or setting \\\midrule
PyTorch & 2.14.1+cu130 (git \texttt{5c48869}) \\
Triton & 3.8.0 \\
CUDA runtime / cuDNN & 13.0 / 9.24.0 \\
cuBLAS wheels & 13.1.1.3, 13.4.3.11, 13.8.2.12 \\
Driver & 616.92 (read during the revision runs; not logged per run) \\
\texttt{torch.compile} & \texttt{backend="inductor"}, \texttt{dynamic=False}, \texttt{fullgraph=True} \\
Inductor config & \texttt{force\_disable\_caches}, \texttt{compile\_threads=1}, \texttt{freezing=False}, \texttt{triton.cudagraphs=False} \\
Numerics & FP32, TF32 disabled for matmul and cuDNN, cuDNN deterministic \\\bottomrule
\end{tabularx}
\end{table}

\begin{figure}[tp]
\centering\includegraphics[width=\linewidth]{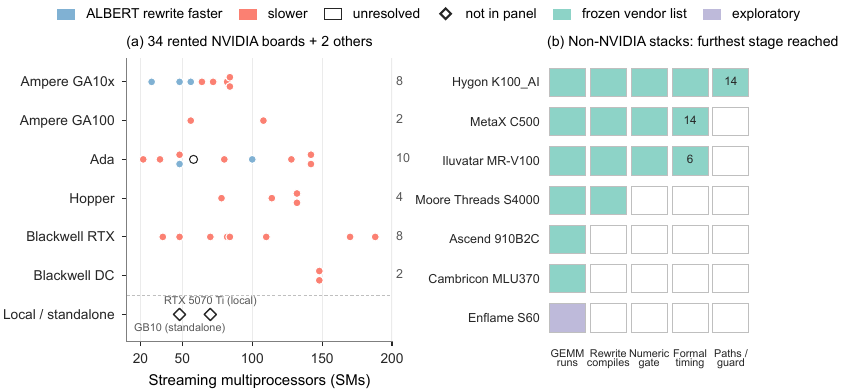}
\caption{NVIDIA devices by SM count (a); non-NVIDIA testing stages and formal timing-cell counts (b).}
\Description{Left: six rows of hardware families with 2 to 10 boards each, spread from 22 to 188 SMs; most dots are red (rewrite slower), five are blue and one is hollow. A separate row shows the local RTX 5070 Ti and the standalone GB10. Right: a five-step ladder for seven non-NVIDIA stacks. Hygon reaches all five steps with 14 cells, MetaX and Iluvatar reach formal timing with 14 and 6 cells, Moore Threads stops after compiling, and Ascend, Cambricon and the exploratory Enflame stop after the first step.}
\label{fig:hardware-coverage}
\end{figure}

Fig.~\ref{fig:hardware-coverage} distinguishes the 34 rented NVIDIA variants from the local RTX~5070~Ti, the standalone GB10, and the non-NVIDIA stacks.

\begin{figure}[tp]
\centering\includegraphics[width=\linewidth]{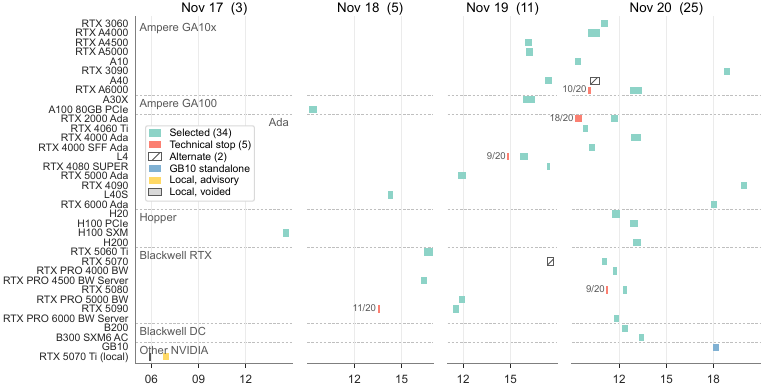}
\caption{44 archived NVIDIA batches (17--20 November 2026, UTC); selected batches took 15--49 minutes (median 25).}
\Description{Four day panels share one row per device. Most rows have a single teal selected batch. Five rows (RTX A6000, RTX 2000 Ada, L4, RTX 5080, RTX 5090) have a short red stopped batch before the teal rerun, labeled 10, 18, 9, 9 and 11 of 20. RTX 5070 and A40 each have an extra hatched alternate batch. GB10 runs on 20 November; the local RTX 5070 Ti has a voided and an advisory batch on 17 November.}
\label{fig:batch-timeline}
\end{figure}

One complete batch per rented variant was used for the cross-board comparison. Where a run stopped early, only the complete rerun entered the panel (Fig.~\ref{fig:batch-timeline}).

In each local NVIDIA capture, eight blocks alternate \texttt{ABBA} and \texttt{BAAB} slot order. Each slot contributes 20 graph replays; the block median $t_{i,X}$ pools the 40 replay times on side $X$. The matched self-control runs $A$ in both slot roles; $t^{0}_{i,1}$ and $t^{0}_{i,2}$ denote their medians. For block $i$ the observed and control ratios are
\begin{equation}\label{eq:step-ratio}
 r_i=\frac{t_{i,B}}{t_{i,A}}, \qquad c_i=\frac{t^{0}_{i,2}}{t^{0}_{i,1}}.
\end{equation}
For vectors of measurements $x$ and matching controls $z$, define the direction rule
\begin{equation}\label{eq:range-rule}
 D(x,z)=\begin{cases}
 -1 & \max_i x_i<\min_i z_i,\\
 +1 & \min_i x_i>\max_i z_i,\\
 0 & \text{otherwise}.
 \end{cases}
\end{equation}
Applied to $(r,c)$, $D=-1$ marks $B$ faster, $D=+1$ slower and $D=0$ unresolved; no confidence interval is formed. The 34-board panel keeps its own frozen rule: an $A/A$ gate plus a block-bootstrap interval excluding zero (Supplementary Table~S1). The local runs store only block medians, so that rule was applied at block level, with 10,000 bootstrap draws. The block-level analysis covered the 332 captures of the original cells from the archived process pair and the two new ones of Section~\ref{sec:method-prospective}. Of the 123 captures that the range rule resolved, it agreed on all but two, which failed its $A/A$ gate, and it reversed none. It also resolved 42 of the 209 captures that the range rule left open, 22 faster and 20 slower, 123 against 163 in total.

Of the 34 models in the static inventory, 13 were selected: inventory succeeded and at least two eligible calls remained fused in each. Swin-Tiny failed the stock numerical check, leaving eight held-out and four development models. At batch size~1, crossing these 12 models with cuBLAS releases 13.1.1.3 and 13.8.2.12 and two requested backend preferences gives 48 cells. Each model--release pair runs both backends in two fresh processes with their order reversed. One resolved position suffices for the primary verdict; a stricter count requires both positions to agree, and opposite resolved positions form a conflict. The backend setting records the requested preference and does not show which kernels ran. Four models also received a post hoc larger-batch check.

A release change recompiles both programs in a fresh process; a backend switch reuses the compiled pair. Table~\ref{tab:evidence-scopes} separates the hardware, software and model comparisons; the same 48 native cells enter two of its rows.

\begin{figure}[tp]
\centering\includegraphics[width=\linewidth]{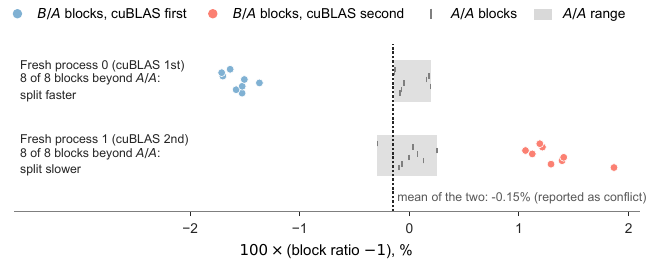}
\caption{Opposite whole-step verdicts for ELECTRA-small across two capture orders (RTX~5070~Ti, cuBLAS~13.1.1.3).}
\Description{In the cuBLAS-first process all observed ratios are below its control range; in the cuBLAS-second process all are above. The dashed two-capture mean lies close to zero between them.}
\label{fig:capture-conflict}
\end{figure}

\begin{table}[tbp]
\centering\small
\caption{Units of evidence, protocol, supplement records and scope of inference for RQ1--RQ3.}
\label{tab:evidence-scopes}
\begin{tabularx}{\linewidth}{@{}>{\raggedright\arraybackslash}p{1.7cm}>{\raggedright\arraybackslash}X>{\raggedright\arraybackslash}p{2.3cm}>{\raggedright\arraybackslash}X@{}}\toprule
Contrast & Unit and controlled comparison & Protocol and records & Scope of inference \\\midrule
Hardware and library (RQ1) & One selected run on each of 34 board variants; separate same-device release and backend checks. & Panel rule; Tables~S1--S8, \texttt{panel\_timings.csv}, span table. & A panel pattern motivates a dispatch check; a cross-board difference alone does not isolate a library effect. \\[2pt]
Native split versus keep (RQ2) & 12 numerically valid models, two releases and two backend settings on one RTX board; two further process pairs per cell. & Range rule (Equation~\ref{eq:range-rule}); native-pass cells, replication cells. & A within-backend whole-step decision at batch~1; not a ranking of backend speeds. \\[2pt]
Replay versus whole step, retrospective (RQ3) & 48 native cells plus eight development rewrite cells. Direction and fallback choice are scored separately. & Rule frozen after held-out outcomes; 56 probe decisions. & Only 26 cells have a measured winner; unresolved cells have no directional ground truth. \\[2pt]
Replay versus whole step, prospective (RQ3) & 86 new cells in four sets on the same board (Section~\ref{sec:method-prospective}). & Protocol frozen before timing; prospective cells, probe costs. & 36 cells have a measured winner; new workloads and a new release, not new hardware. \\\bottomrule
\end{tabularx}
\end{table}
For ELECTRA-small, when cuBLAS ran first, its eight $B/A$ blocks lay between $-1.71\%$ and $-1.37\%$, below the corresponding $A/A$ range ($-0.14\%$ to $+0.19\%$). When cuBLAS ran second, all eight blocks sat above their self-control, from $+1.06\%$ to $+1.87\%$ versus $-0.29\%$ to $+0.25\%$. Averaging the two capture medians gives a small negative estimate ($-0.15\%$), yet the two captures resolved in opposite directions (Fig.~\ref{fig:capture-conflict}). The cell is recorded as a conflict; the two processes differ in more than capture order.

\subsection{Two-Sided Replay Guard}
\label{sec:replay-guard}
\begin{figure}[tp]
\centering\includegraphics[width=\linewidth]{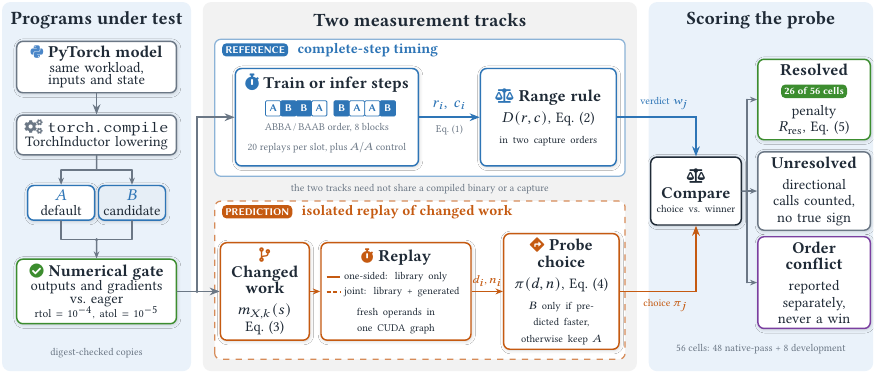}
\caption{The guard uses CUDA Graphs~\cite{cuda_graphs} for replay (lower track); whole-step timing checks its choice (upper track).}
\Description{A solid upper track times complete steps against an A/A control and may resolve, remain unresolved, or conflict across capture orders. A dashed lower track times changed library calls alone or jointly with changed generated kernels. The paths meet only when the probe's program choice is evaluated.}
\label{fig:oracle-flow}
\end{figure}

For a fixed workload, device and library configuration, a pair that fails the numerical check is excluded. Otherwise the guard returns a direction and a program recommendation without using the whole-step winner (Fig.~\ref{fig:oracle-flow}).

\noindent\textbf{1. Subtract common work.} One step is recorded per program. External GEMM calls are matched by operation, shapes, strides, offsets and dtypes; Triton launches are matched by descriptor with normalized kernel identifiers. For descriptor $s$ of kind $k$, program $X$ keeps only its excess count over the other program $\bar X$:
\begin{equation}\label{eq:changed-work}
 m_{X,k}(s)=\big[n_{X,k}(s)-n_{\bar X,k}(s)\big]_+, \qquad [u]_+=\max(u,0).
\end{equation}
The release sweep reuses the descriptors recorded under cuBLAS~13.1.

\noindent\textbf{2. Replay the remainder.} For each program, the unmatched library calls and then the unmatched Triton launches are captured in one CUDA graph on fresh operands, with their counts preserved. The slot order alternates between \texttt{ABBA} and \texttt{BAAB} over eight blocks, with 20 replays per slot. Let $d_i$ be the difference in block-median times ($B-A$, in \micro s) and $n_i$ the same difference with $A$ in both roles. Replay does not preserve the original interleaving or cache state.

\noindent\textbf{3. Recommend a program.} $D(d,n)$ from Equation~\eqref{eq:range-rule} gives the predicted direction; on an abstention, $D=0$, the guard keeps $A$ as a decision, not as evidence that $A$ is faster. The choice is
\begin{equation}\label{eq:probe-action}
 \pi(d,n)=\begin{cases} B & \max_i d_i < \min_i n_i,\\ A & \text{otherwise}.\end{cases}
\end{equation}
Library-only replay uses the same rule but omits the Triton launches.

For \Dtwo{} ELECTRA-small on cuBLAS~13.1, the largest joint difference ($-27.78$\,\micro s) was below the smallest control difference ($-0.67$\,\micro s). Joint replay selected $B$; library-only replay selected $A$.

Let $w_j$ denote the whole-step winner of resolved cell $j$. The candidate-minus-default step difference $\Delta_j$ is computed from the median latencies within each capture and averaged across captures, in \micro s. The cost of wrong selections over the resolved cells $\mathcal R$ is
\begin{equation}\label{eq:resolved-regret}
 R_{\mathrm{res}}(\pi)=\sum_{j\in\mathcal R}\!\left(\mathbf{1}_{\{\pi_j=A,\,w_j=B\}}[-\Delta_j]_+ +\mathbf{1}_{\{\pi_j=B,\,w_j=A\}}[\Delta_j]_+\right).
\end{equation}
Conflicts are reported separately.

The retrospective sample combined 48 native-pass cells with eight archived \Dtwo{} development cells from ALBERT training at batch~1 and ViT-Tiny inference at batch~2. Only the native cells followed the two-position design. Of the 56 cells, 32 were held out by model and 24 were development cells. The sample was fixed before native-pass timing; the scoring rule was fixed before probing the held-out models but after their whole-step outcomes were known. Some archived summaries were reconstructed from stored blocks rather than retimed.

\subsection{Prospective Replication}
\label{sec:method-prospective}

The prospective evaluation used the same RTX~5070~Ti. The cells, the unchanged probe and selection rule of Equation~\eqref{eq:probe-action}, the comparators, the outcome rule and the metrics were specified in a written protocol before timing began. Its SHA-256 digest is in the supplement. The protocol also specified that if joint and library-only replay selected the same program on every resolved new cell, joint replay would be described only as a diagnostic. The protocol specified four new sets: (N1) the 14 original workloads under cuBLAS~13.4.3.11, 28 cells; (N2) the native split in inference mode for DeiT-Small, ViT-Small and ViT-Tiny, 18 cells; (N3) \Dtwo{} on BERT-base, DistilBERT and ELECTRA-small training and DeiT-Small inference, 24 cells; and (N4) the native split under BF16 autocast for ALBERT, BERT, ViT-Base and ViT-Small, 16 cells. Each new cell received one process pair with reversed backend order, scored by the same rule as the survey. Two RQ1 runs, omitted from the protocol and listed in the supplement's erratum, had touched N1: the whole step of \Dtwo{} ALBERT under cuBLAS~13.4, whose two cells thus had known outcomes, and library-only replay on eight cells of four more N1 workloads. A smoke run of \Dtwo{} DistilBERT is excluded from every result. Every new cell was timed again; dropping all ten N1 cells touched before leaves joint replay with 32 of 33 winners (8.9\,\micro s) and library-only replay with 19 of 33 (412.9\,\micro s). Probe shapes were recorded once with cuBLAS~13.1.1.3 and replayed under each release. The same protocol reran the 56 original cells in two further process pairs each and timed every stage with a wall clock.

The protocol was amended twice before any valid whole-step measurement. The first batch ran beside another CUDA benchmark that the harness's process check cannot see under WSL2; a second start passed a new utilization check while desktop programs still used the GPU's 3D engine. Whole-step data from both starts were discarded unscored; shapes and probes from the second start were kept. All valid processes ran behind a check that required no other Python process in WSL and GPU utilization of at most 15\% before each launch. The median $A/A$ block range of the 396 new captures was 1.56\%, close to the 1.70\% of the 96 archived survey captures, but the tail was heavier, with a 90th percentile of 8.06\% versus 4.66\%. The primary analysis keeps every capture; a sensitivity analysis drops the 42 prospective captures whose $A/A$ range exceeded 4.66\%.

%% file: sections/04_rq1_library.tex
\section{RQ1: Hand-off Costs Vary with Library Dispatch}
\label{sec:rq1}
\label{sec:nv-gemm-library}

Under \Dtwo{}, program $A$ runs \texttt{mm} followed by a generated bias addition and $B$ runs \texttt{addmm} at 37 ALBERT sites. Generated Triton launches per training step fell from 182 to 145. The step slowed on 28 of 34 rented board variants, sped up on five and remained unresolved on one; Supplementary Tables~S1 and~S7 list the verdicts. The panel excludes the local RTX~5070~Ti and the standalone GB10.

The largest slowdowns occurred mainly where library launches replaced the removed Triton work. On nine boards, all four Hopper boards among them, $B$ added 36 or 37 net non-Triton launches with split-K or large-K kernels absent from $A$. These boards include five of the six largest slowdowns and had a median penalty of 9.7\%, although the standard RTX~4000 Ada sped up. The 17 boards that lost 36 or 37 net non-Triton launches had a median slowdown of 1.6\%. These post hoc counts locate path changes but, without per-call times, cannot attribute the penalty among them. %

On ViT-Tiny inference, \Dtwo{} removed 36 Triton launches on every board except H20, where the count stayed flat. Of those 33 boards, 31 sped up with a median $B/A$ of 0.964 (Supplementary Table~S4) and two slowed. Post hoc net non-Triton counts were unchanged on 29 of them, including H100 SXM and H200, which sped up on ViT-Tiny but slowed on ALBERT.

\begin{figure}[tp]
\centering\includegraphics[width=\linewidth]{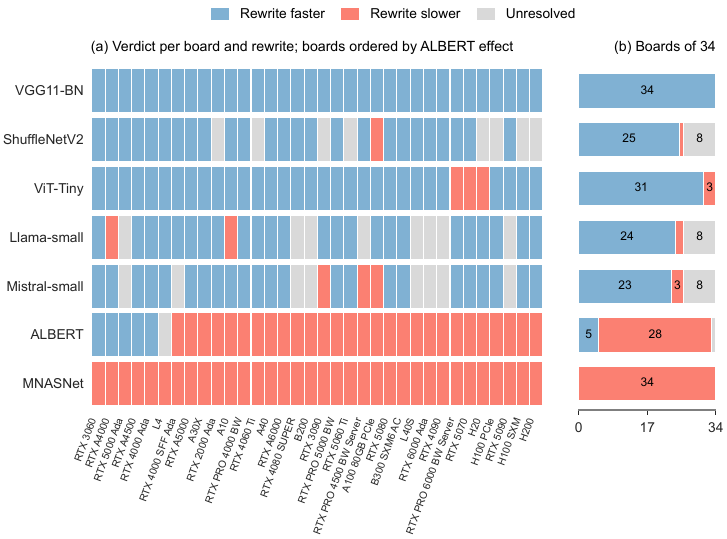}
\caption{Whole-step verdicts for seven rewrites across 34 rented GPU variants.}
\Description{A seven-row grid of 34 board columns. VGG11-BN is faster on all 34 boards and MNASNet slower on all 34. ShuffleNetV2, ViT-Tiny, Llama-small and Mistral-small are mostly faster, with up to eight unresolved boards. ALBERT is slower on 28 boards, faster on five and unresolved on one.}
\label{fig:panel-heatmap}
\end{figure}

Fig.~\ref{fig:panel-heatmap} shows seven distinct rewrites on the 34 boards. Only ALBERT and MNASNet were mostly slower: VGG11-BN sped up on all 34 boards, including the 28 that slowed ALBERT, and ShuffleNetV2, ViT-Tiny, Llama-small, and Mistral-small sped up on 23--31.

\subsection{Library Dispatch Changes Across Releases on RTX}

\begin{figure}[tp]
\centering
\includegraphics[width=0.78\linewidth]{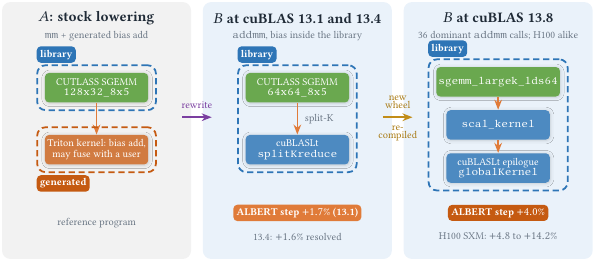}\\[3pt]
{\footnotesize (a) Kernel paths for the 36 dominant rewritten calls on RTX~5070~Ti}\\[6pt]
\includegraphics[width=\linewidth]{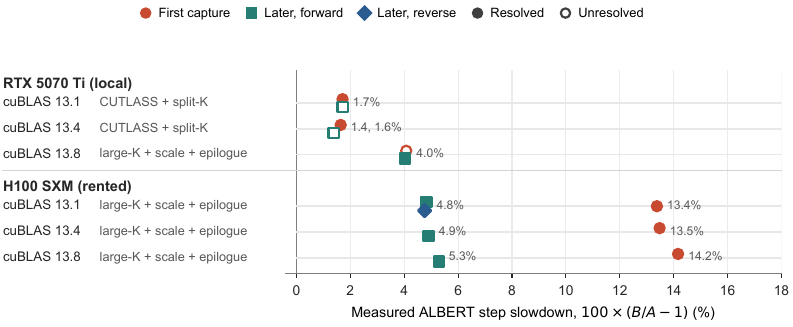}\\[2pt]
{\footnotesize (b) Measured per-capture step slowdowns across cuBLAS releases}
\caption{Profiled ALBERT paths, including CUTLASS~\cite{cutlass} (a), and measured slowdowns per capture (b).}
\Description{Two stacked panels. Top (a): three columns showing stock A running a 128 by 32 CUTLASS SGEMM followed by a generated Triton bias kernel, rewrite B at cuBLAS 13.1 and 13.4 running a 64 by 64 CUTLASS SGEMM followed by a cuBLASLt split-K reduction, and rewrite B at cuBLAS 13.8 running a large-K SGEMM, scaling kernel and cuBLASLt epilogue, matching H100. Bottom (b): a dot plot of all 13 measured captures across releases 13.1, 13.4 and 13.8 on RTX 5070 Ti and H100 SXM, distinguishing first, later-forward and later-reverse captures and resolved versus unresolved verdicts. On RTX 5070 Ti, slowdown shifts from 1.4--1.7 percent at 13.1 and 13.4 to 4.0--4.1 percent at 13.8; on H100 SXM, later captures show 4.8--5.3 percent and first captures 13.4--14.2 percent.}
\label{fig:dispatch-paths}
\end{figure}

Changing only the cuBLAS wheel on one RTX~5070~Ti shifted ALBERT's cuBLAS dispatch at 13.8 and widened the resolved penalty from 1.7\% at 13.1, with 13.4 close behind, to 4.0\%. The 4.0\% comes from a later capture; the first capture had a similar point estimate but stayed unresolved (Fig.~\ref{fig:dispatch-paths}, Tables~\ref{tab:e5-span} and~\ref{tab:nv-cublas-versions}). Between 13.4 and 13.8, the 36 dominant rewritten calls, $128{\times}768$ by $768{\times}768$ products, switched from a $64{\times}64$ CUTLASS~\cite{cutlass} SGEMM plus split-K reduction to H200's large-K SGEMM, scaling kernel, and cuBLASLt epilogue. Over the same releases, stock kernel names and counts stayed fixed. The 37th call is the $K{=}128$ embedding projection. Within each variant, path-normalized wrappers and cached CUBIN \texttt{.text} sections matched across releases. %

Under cuBLAS~13.1 on RTX, switching runtime backend preference reused the compiled pair per process. Among the 24 cuBLAS blocks, 23 favored $A$. One cuBLAS capture resolved, whereas no cuBLASLt capture resolved. cuBLAS shrank SGEMM tiles while cuBLASLt kept stock tiles and changed split-K reductions. Only the first of three cuBLAS-first captures carried 67 extra device copies per step on both sides, 66 \texttt{memcpy128} and one \texttt{memcpy32\_post}. Across local releases and backends, MNASNet kept constant library kernels and a 2.3--3.0\% slowdown; its intervention alters generated reductions, not GEMMs. %

To locate the 13.8 increase, calls were first profiled in isolation on RTX. Their medians implied a 123--139\,\micro s step penalty across the 36 dominant calls, though the main GEMM kernels of the two rewritten paths differed by only about 13\,\micro s. All 37 changed calls were then replayed in one CUDA graph, with the event span taken over 200 replays and kernel times over 50 (Table~\ref{tab:e5-span}). At 13.1 and 13.4, with two kernels per rewritten call, span and kernel sum grew alike. At 13.8, each dominant call ran a memset, a scaling kernel, the large-K SGEMM and an epilogue, adding 72 launches. Of the kernel-sum gap, 136.5\,\micro s lay in the GEMM kernels and 15.3\,\micro s in the others, as $B$'s three small kernels, 100.0\,\micro s in total, replaced an 84.7\,\micro s split-K reduction on $A$. The remaining 92\,\micro s is the difference between span and kernel sum: on $A$ the kernel sum exceeded the span by 43.6\,\micro s, whereas on $B$ the span exceeded the kernel sum by 48.4\,\micro s. Taken from separate event-span and kernel-sum replays, this residual is compatible with launch overhead but does not measure it. Relative to 13.1, the span difference grew by 143.1\,\micro s: 45.6\,\micro s in the GEMM kernels, 11.2\,\micro s in the others and 86.3\,\micro s in the residual. %

\begin{table}[tbp]
\centering\small
\caption{Graph replay of ALBERT's 37 changed library calls on RTX~5070~Ti (cuBLAS backend): event span and summed kernel time (\micro s), stock calls $A$ $\to$ rewritten calls $B$.}
\label{tab:e5-span}
\begin{tabular}{@{}lrrrrr@{}}\toprule
cuBLAS & Span & Kernel sum & Kernels & $\Delta$ span & $\Delta$ kernel sum \\\midrule
13.1 & 688.6 $\to$ 789.3 & 702.0 $\to$ 797.0 & 74 $\to$ 74 & $+100.8$ & $+95.0$ \\
13.4 & 689.0 $\to$ 790.4 & 716.2 $\to$ 816.0 & 74 $\to$ 74 & $+101.4$ & $+99.8$ \\
13.8 & 684.5 $\to$ 928.3 & 728.1 $\to$ 879.9 & 74 $\to$ 146 & $+243.9$ & $+151.8$ \\\bottomrule
\end{tabular}
\end{table}

On the rented H100 SXM, cuBLAS kept the same dominant rewritten path across all three releases. First captures slowed by 13.4--14.2\%, near the panel's first-capture estimate of 12.9\%, and later captures by 4.8--5.3\%, although the profiled kernel-time difference stayed at 500--539\,\micro s per step. The local 4.0\% came from a later capture and is not directly comparable with the panel estimate. First captures matched the panel's 691 stock kernels and added 67 device-copy launches per step on both sides that vanished later. Because step and profile timings came from separate runs, the copies' share of the first-capture excess is undetermined. Across the 332 captures of the 56 original cells on RTX, first captures likewise carried up to 67 copies on $A$, with a median of one, and later captures none. The copies did not amplify slowdowns: the median absolute $B/A$ change under cuBLAS was 2.05\% in the 84 first and 2.68\% in the 84 later captures. H100 runs matched inputs, initial state and launch counts across releases, but their wrapper sources were not archived. Backend switches reused the compiled pair per process, with cuBLASLt slowing ALBERT by 0.3--0.6\% across mixed positions (Table~\ref{tab:nv-h100}). %

In isolated FP32 replay, 40 of 96 family-by-geometry groups contained both a board with seven positive block differences and one with seven nonpositive differences (Table~\ref{nvarch:geomgrid}). Each of the 34 boards was held out in turn. Its seven $B/A$ ratios were predicted using either the median of all other boards or the median of the other boards in its family. Across 238 comparisons, the family median lowered this error from 1.57 to 1.17 (25.9\%), measured as mean $100\,|\ln\hat r-\ln r|$. Sign accuracy did not improve: of the 213 resolved comparisons, the family median got 197 right and the median of all other boards 199. This post hoc comparison had no significance test; the folds are in the supplement. %

\subsection{Per-GEMM Tuning Does Not Settle Bias Placement}

Overriding Inductor's native pointwise-user check in a three-model RTX pilot under cuBLAS~13.1 resolved one split win each for ALBERT, $-1.2\%$, and ConvNeXt-Tiny, $-3.0\%$, where 15 calls dropped the large-K/scale/epilogue path. BERT and all three cuBLASLt runs stayed unresolved. %

Per-GEMM autotuning over ATen and Triton candidates kept all 37 rewritten ALBERT \texttt{addmm} calls on the library path. $B$ measured 4.9--5.2\% slower across two unresolved captures at 13.8, and resolved a 0.6\% win in one 13.1 capture that was confounded by differing batched-attention GEMM kernels. An AOTInductor issue reports similarly variable cuBLAS/Triton autotune choices~\cite{pytorch180811}. %

Library-only replay agreed on five of nine resolved RTX-pilot cells, disagreed on one and abstained on three. It also gave directions on all nine unresolved RTX cells and agreed on all six H100 ALBERT cells. %

\textbf{Answer to RQ1:} Yes. Removing 37 generated launches slowed ALBERT on 28 of 34 boards. On RTX~5070~Ti, updating only the cuBLAS wheel shifted the rewritten calls' library path and widened the resolved penalty from 1.7\% to 4.0\% under matching normalized wrappers; in graph replay, part of the 13.8 increase lay in the main GEMM and the largest share in an unassigned residual.

%% file: sections/05_rq2_scope.tex
\section{RQ2: Split Wins Depend on the BLAS Backend}
\label{sec:rq2}

At batch size~1 on RTX~5070~Ti, splitting Inductor's retained \texttt{addmm} calls won 17 of 24 cuBLAS cells and none of the 24 cuBLASLt cells. The cells cover 12 models and two releases; only model identities are held out.

\begin{figure}[tp]
\centering
\includegraphics[width=\linewidth]{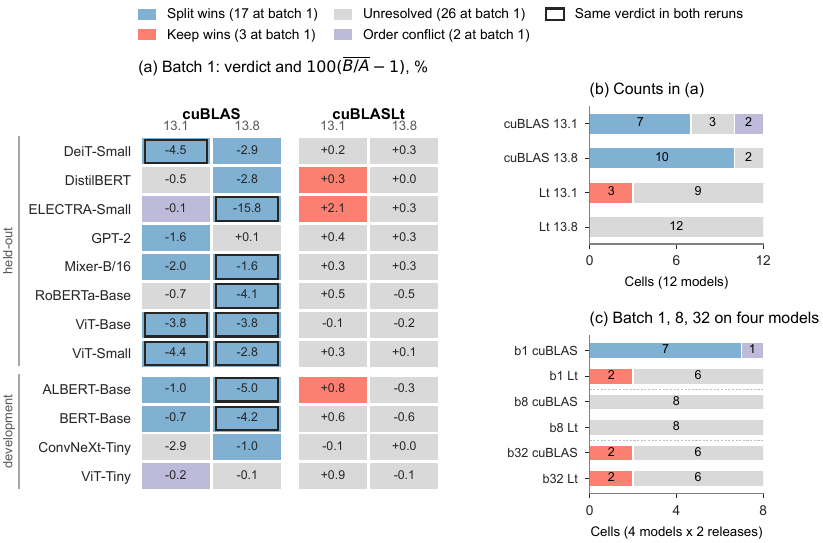}
\caption{Split verdicts by BLAS backend and batch size; outlines mark verdicts reproduced in both reruns.}
\Description{A 12-row by 4-column grid. Under cuBLAS most cells are split wins, with two order conflicts; ten of the split wins are outlined because both reruns reproduced them. Under cuBLASLt, three cells at release 13.1 are keep wins and the rest are unresolved. The stacked bars count 7 and 10 split wins under cuBLAS 13.1 and 13.8, three keep wins under cuBLASLt 13.1 and twelve unresolved cells under cuBLASLt 13.8. In the batch-size panel, the four matched models give seven split wins and one conflict under cuBLAS at batch 1, all sixteen cells unresolved at batch 8, and two keep wins per backend at batch 32.}
\label{fig:rq2-landscape}
\end{figure}

Fig.~\ref{fig:rq2-landscape} and Table~\ref{tab:rq2-per-model} compare programs within each backend. cuBLAS favored splitting in 12 of 16 held-out and five of eight development cells, with five unresolved and two capture-order conflicts. cuBLASLt left 21 unresolved and favored keeping \texttt{addmm} in three under 13.1 (ALBERT, DistilBERT, ELECTRA-small). Requiring both capture positions to agree leaves nine cuBLAS split wins and zero cuBLASLt keep wins.

All 48 cells were rerun in two fresh process pairs, giving six captures per cell (Table~\ref{tab:rq2-replication}). No archived direction was reversed. Of the seven cuBLAS split wins not reproduced in both new pairs, four were under 13.1; the ELECTRA-small conflict recurred in one pair and ViT-Tiny stayed unresolved in both. Ten archived unresolved cells resolved in at least one new pair: three under cuBLAS, all favoring the split, and seven under cuBLASLt, all favoring \texttt{addmm}. Across every pair, split wins occurred only under cuBLAS and keep wins only under cuBLASLt.

\begin{table}[tbp]
\centering\small
\caption{Replication of the 48 native-split cells in two new process pairs. F, S, ! and U count split wins, keep wins, order conflicts and unresolved cells.}
\label{tab:rq2-replication}
\begin{tabular}{@{}lcc@{}}\toprule
 & cuBLAS & cuBLASLt \\\midrule
Archived verdict (F/S/!/U) & 17/0/2/5 & 0/3/0/21 \\
Archived, both positions agree (F/S) & 9/0 & 0/0 \\
Archived winner resolved again in both / one / no new pair & 10 / 6 / 1 & 0 / 3 / 0 \\
Archived winner reversed in a new pair & 0 & 0 \\
Archived unresolved, resolved in a new pair & 3 of 5 (all F) & 7 of 21 (all S) \\\bottomrule
\end{tabular}
\end{table}

Every resolved cell and both conflicts showed changed library kernel names or per-step counts in at least one capture position; all seven cells without an observed change stayed unresolved, alongside 19 of 41 with a change. Under cuBLAS, 11 of 12 cells where the native program launched more library kernels favored splitting, yet speedups did not require fewer launches. For example, on ELECTRA-small under cuBLAS~13.8, splitting switched the GEMM tile and added 49 library and 37 Triton launches while cutting profiled library time by 133--262\,\micro s and speeding up the step. By contrast, under cuBLASLt~13.1 the same model kept library launch counts fixed, switched its split-K reduction, and favored keeping \texttt{addmm}.

A post hoc check reran ALBERT, ELECTRA-small, ViT-Base and ViT-Small under both releases at larger batches (Fig.~\ref{fig:rq2-landscape}(c)). All 16 batch-8 cells were unresolved, including all seven batch-1 cuBLAS split wins. At batch~32, the four ALBERT cells favored keeping \texttt{addmm}, with mean $B/A$ between 1.0067 and 1.0094, reversing two batch-1 wins, while the other 12 cells were unresolved. %

On ALBERT, batch size also changes what the override touches: of 73 bias-add sites, Inductor already splits 24 at batch~1 and 60 at batch~32, where all 48 sites of the $768\times768$ projections split natively. The override flips 49 sites at batch~1 but only 13 at batch~32, all with identical reshape users, according to a post hoc census. The batch-32 comparison thus changes both batch size and the set of flipped sites, so the reversal cannot be attributed to a single library algorithm.

\textbf{Answer to RQ2:} At batch~1 on RTX~5070~Ti, splitting won 17 of 24 cuBLAS cells and none of the 24 cuBLASLt cells, where three favored keeping \texttt{addmm} and 21 were unresolved. Two fresh process pairs reversed no verdict and reproduced 10 of 20 winners in both pairs. On four retested models, all 16 batch-8 cells were unresolved and the four batch-32 ALBERT cells favored keeping \texttt{addmm}.

%% file: sections/06_rq3_guard.tex
\section{RQ3: Evaluating the Two-Sided Replay Guard}
\label{sec:rq3}

\begin{figure}[t]
\centering
\includegraphics[width=\linewidth]{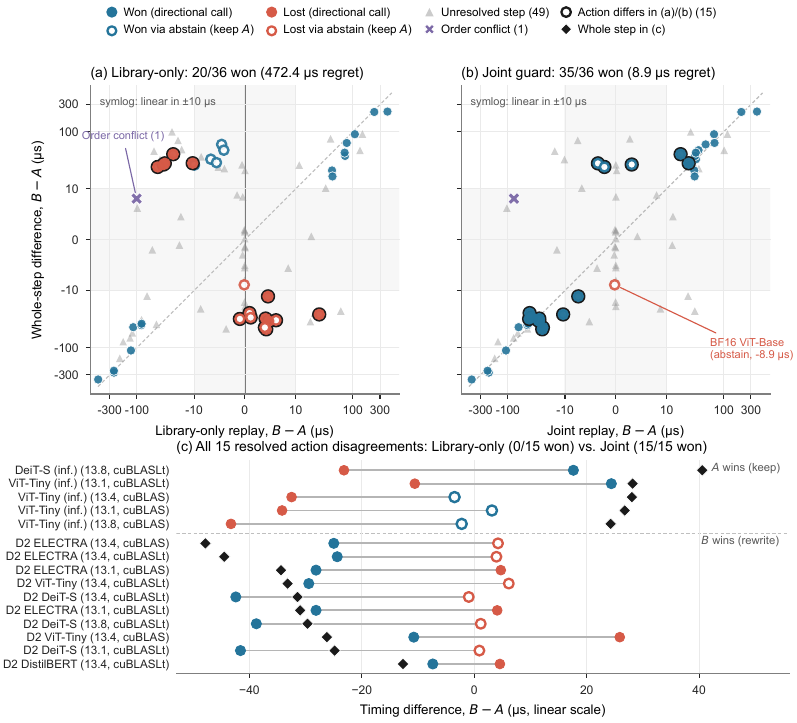}
\caption{Replay versus whole-step differences on RTX~5070~Ti: 36 of 86 comparisons resolved, 49 unresolved, one conflict.}
\Description{Three-panel vector plot of all 86 prospective comparisons on RTX 5070 Ti. Panels (a) library-only replay and (b) joint replay share a symmetric-log scale against whole-step latency difference (B minus A in microseconds), with zero lines, a diagonal reference, translucent triangles for 49 unresolved steps, one cross for an order conflict, solid circles for directional calls, hollow circles for abstentions that fall back to A, and dark outer rings on the 15 resolved cells where the two probes choose different programs. Library-only chooses 20 of 36 winners (472.4 microseconds regret); joint replay chooses 35 of 36 (8.9 microseconds regret from one BF16 ViT-Base abstention). Panel (c) shows all 15 resolved disagreements on a linear scale, where library-only wins 0 of 15 and joint wins 15 of 15.}
\label{fig:rq3-guard}
\end{figure}

Of 56 retrospective cells, 26 resolved, 28 were unresolved and two had order conflicts. Fig.~\ref{fig:rq3-guard} compares both probes on the 86 prospective cells.

On the 26 resolved cells of the retrospective sample (Tables~\ref{tab:rq3-guard} and~\ref{tab:split-fallback}), joint replay predicted 22 directions correctly and abstained four times; after fallback it had selected 24 winners. Library-only replay made 19 correct calls, three wrong ones, all on development cells, and four abstentions, for 21 winners, compared with five winners for Inductor's default and 19 for always splitting. Resolved regret, Equation~\eqref{eq:resolved-regret}, totaled 34.0\,\micro s for joint replay, 166.2\,\micro s for library-only replay, 216.7\,\micro s for always splitting, and 3,365.6\,\micro s for the default. Joint replay's regret was 99.0\% below the default's and 84.3\% below always splitting. Both probes tied on the 14 resolved held-out cells with 12 correct calls and two winning abstentions. Extending held-out scoring to all 32 cells by mean-difference sign yields 46.6\,\micro s versus 235.8\,\micro s regret, a gap confined to cells without a confirmed winner.

Across the four prospective sets (Table~\ref{tab:rq3-prospective}, Fig.~\ref{fig:rq3-guard}(a)--(b)), whole-step timing resolved 36 of 86 cells, left 49 unresolved and found one conflict. Joint replay predicted 32 directions correctly, none in the opposite direction, and abstained four times, choosing 35 winners (8.9\,\micro s resolved regret). Library-only replay predicted 15 correctly, nine in the opposite direction, and abstained 12 times; it chose 20 winners with 472.4\,\micro s. Always splitting chose 16 winners (659.6\,\micro s), always keeping \texttt{addmm} 20 (1,853.8\,\micro s), and Inductor's default 18 (1,447.9\,\micro s). Joint replay's regret was 99.4\% below the default's and 98.7\% below always splitting. All of it came from BF16 ViT-Base under cuBLAS~13.8, where no unmatched call or launch remained in the recording and every probe abstained.

\begin{table}[tbp]
\centering\small
\caption{Prospective cells: winning choices / summed regret (\micro s) on resolved cells, per set and pooled. The last column counts resolved cells where joint and library-only replay chose different programs.}
\label{tab:rq3-prospective}
\begin{tabular}{@{}lrrrrr@{}}\toprule
Set (cells, resolved) & Default & Always split & Library only & Joint & Differ \\\midrule
cuBLAS 13.4 (28, 9) & 2 / 1104.2 & 6 / 119.6 & 7 / 59.4 & 9 / 0.0 & 2 \\
Native split, inference (18, 11) & 9 / 78.6 & 2 / 283.7 & 6 / 147.8 & 11 / 0.0 & 5 \\
\Dtwo{}, new workloads (24, 15) & 7 / 256.3 & 7 / 256.3 & 7 / 256.3 & 15 / 0.0 & 8 \\
Native split, BF16 (16, 1) & 0 / 8.9 & 1 / 0.0 & 0 / 8.9 & 0 / 8.9 & 0 \\\midrule
Pooled (86, 36) & 18 / 1447.9 & 16 / 659.6 & 20 / 472.4 & 35 / 8.9 & 15 \\
Both positions agree (86, 24) & 12 / 1173.4 & 10 / 408.8 & 12 / 353.6 & 24 / 0.0 & -- \\
Noisy captures removed (86, 35) & 17 / 1447.9 & 15 / 659.6 & 19 / 472.4 & 34 / 8.9 & -- \\\bottomrule
\end{tabular}
\end{table}

In all 15 resolved cells where the two probes chose different programs, the library-only difference was small or reversed, whereas the Triton-only difference matched the whole-step sign (Fig.~\ref{fig:rq3-guard}(c)). On \Dtwo{} ELECTRA-small under cuBLAS~13.1, library-only replay favored $A$ by $4.7$\,\micro s, while Triton-only and joint replay favored $B$ by $32.8$ and $28.2$\,\micro s; $B$ won the whole step by $34.4$\,\micro s. On ViT-Tiny inference under cuBLASLt~13.1, library-only replay favored splitting by $10.6$\,\micro s, Triton-only favored keeping \texttt{addmm} by $36.8$\,\micro s, and splitting slowed the step by $28.2$\,\micro s. Joint replay, including fallback, selected the measured winner in all 15. It keeps its advantage in both stricter rows of Table~\ref{tab:rq3-prospective}: one requires capture-order agreement, the other, post hoc, drops the 42 captures whose $A/A$ range exceeded the archived 90th percentile of 4.66\%.

Library and Triton differences and their controls were also summed block by block. Summed and joint replay selected the same program in all 56 retrospective cells and in 84 of the 86 prospective cells; both differing cells were unresolved, so choices and regret matched on every resolved cell. Directional predictions differed slightly: 23 versus 22 of 26 correct retrospectively, and 32 of 36 for both prospectively.

\begin{table}[tp]
\centering\small
\caption{Directional predictions and winning choices on resolved cells. Abstentions are split by whether falling back to $A$ kept the winner.}
\label{tab:split-fallback}
\begin{tabular}{@{}llrrrrc@{}}\toprule
Sample & Probe & Correct & Wrong & \multicolumn{2}{c}{Abstain (kept / lost)} & Winning choices \\\midrule
Development & Library only & 7 & 3 & 0 & 2 & 7/12 \\
 & Joint & 10 & 0 & 0 & 2 & 10/12 \\\midrule
Held out & Library only & 12 & 0 & 2 & 0 & 14/14 \\
 & Joint & 12 & 0 & 2 & 0 & 14/14 \\\midrule
Prospective & Library only & 15 & 9 & 5 & 7 & 20/36 \\
 & Joint & 32 & 0 & 3 & 1 & 35/36 \\\bottomrule
\end{tabular}
\end{table}

Two retrospective development cells diverge the same way (Table~\ref{tab:rq3-errors}). On native ALBERT under cuBLASLt~13.1, library-only replay favored $B$ at $-16.4$\,\micro s, while Triton-only replay, joint replay and the whole step favored $A$ at $+48.1$, $+32.4$ and $+52.1$\,\micro s. On \Dtwo{} ViT-Tiny under cuBLAS~13.1, library-only replay favored $A$ at $+30.7$\,\micro s, while Triton-only replay and the whole step favored $B$ at $-34.2$ and $-18.5$\,\micro s; joint replay, at $-0.6$\,\micro s, abstained and lost on fallback. Together with the 13.8 ViT-Tiny fallback, this accounts for all 34.0\,\micro s of joint replay's retrospective regret. Its two held-out abstentions, on DistilBERT and ELECTRA-small, correctly kept $A$.

Directions on unresolved cells cannot be scored. Joint replay issued them in 20 of the 28 retrospective and 25 of the 49 prospective unresolved cells. An in-sample oracle that splits under cuBLAS and keeps \texttt{addmm} under cuBLASLt matches all 20 resolved retrospective native-pass winners.

\subsection{Probe Costs and Larger Batches}

At batch sizes 8 and 32, only four of 32 post hoc cells resolved, all of them batch-32 ALBERT splits that ran slower. Joint replay predicted three of these slowdowns and abstained once, retaining $A$ on all 32 cells; library-only replay abstained on all four, so both probes chose the same as the default. Switching the whole backend lies outside the guard. As point estimates on the default program, without a cross-backend $A/A$ gate, cuBLASLt shifted mean latency by a median $+12.4\%$ over cuBLAS and beat the faster cuBLAS variant in only 1 of 24 pairs. %

Table~\ref{tab:probe-cost} gives wall-clock stage times over the 43 prospective model--release pairs, each run under both backends. A whole-step retest, two compiled processes covering both backends and orders, took a median 83.6\,s (39.5--265.6\,s). Call multisets are recorded once per workload and reused across releases and backends, leaving each replay variant near 1.5\,s per release; summed replay needs an extra Triton-only pass. Across all 86 cells, recording 25 workloads (736\,s) plus joint timing (71\,s) took 806\,s, 21\% of the 3,787\,s whole-step total; building the probes added 4\,s, with process start-up untimed. %

\begin{table}[tbp]
\centering\small
\caption{Wall-clock cost per model and library release (both backends) on the 86 prospective cells: median, and total over the run, in seconds.}
\label{tab:probe-cost}
\begin{tabular}{@{}lrr@{}}\toprule
Stage & Median & Total \\\midrule
Whole-step retest (two processes, compile included) & 83.6 & 3,787 \\
Record both programs' calls (once per workload) & 29.7 & 736 \\
Build the replay probes & 0.01 & 4 \\
Library-only replay & 1.41 & -- \\
Joint replay & 1.48 & 71 \\
Summed replay (library-only + Triton-only) & 1.51 & -- \\\bottomrule
\end{tabular}
\end{table}

Probe setup time $C$ (s) is recovered from the mean per-step saving over the default, $\bar s$ (\micro s), taken over all resolved cells with zero for cells without a saving. Regret reduction and whole-step confirmation are left out. Break-even after $N$ steps requires
\begin{equation}\label{eq:break-even}
 N \bar s \;\geq\; 10^6 C.
\end{equation}
Across the 36 resolved prospective cells, joint replay yielded $\bar s = 40.0$\,\micro s, with 17 cells with a saving and 19 without. Equation~\eqref{eq:break-even} gives about 37,000 steps at median timed-replay $C = 1.48$\,s, and adding median 29.7\,s recording gives about 780,000. Both are order-of-magnitude estimates.

\textbf{Answer to RQ3:} Across 86 prospective RTX~5070~Ti comparisons, the guard chose 35 of 36 measured winners versus 20 for library-only replay (8.9 versus 472.4\,\micro s regret), winning all 15 resolved disagreements by counting changed Triton launches; summed replays made the same choices. The probes tied on the 14 resolved retrospective held-out cells.

%% file: sections/065_domestic.tex
\section{The Backend Reverses the Choice on Hygon}
\label{sec:domestic}

On one Hygon K100\_AI DCU, switching backends reversed the measured choice for ALBERT while keeping the compiled pair fixed. Transfer was tested on six prespecified accelerator stacks, separately from the NVIDIA sample. Five reached the smoke stage and three yielded formal timing (Table~\ref{tab:domestic}), with per-setting records for the timed stacks in the electronic supplement. A stack entered timing once the rewrite applied and the numerical check passed.

\begin{figure}[tp]
\centering\includegraphics[width=\linewidth]{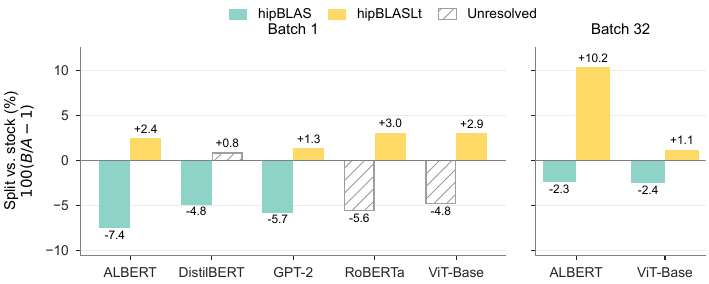}
\caption{Effect of bias splitting within each Hygon BLAS backend at two batch sizes.}
\Description{At batch one, ALBERT and GPT-2 give resolved wins for splitting under hipBLAS but losses under hipBLASLt. At batch 32 both tested models, ALBERT and ViT-Base, reverse in the same way. The figure includes all fourteen measured cells, including the three unresolved ones.}
\label{fig:hygon-transfer}
\end{figure}

\begin{table}[tbp]
\centering\small
\caption{Non-NVIDIA stacks that reached the prespecified smoke test, the measurement each reached, and departures from the frozen protocol (all recorded before or outside the scored results).}
\label{tab:domestic}
\begin{tabularx}{\linewidth}{@{}>{\raggedright\arraybackslash}p{1.75cm}>{\raggedright\arraybackslash}p{2.0cm}>{\raggedright\arraybackslash}X>{\raggedright\arraybackslash}X@{}}\toprule
Device & Software stack & Measurement reached & Departure from frozen protocol \\\midrule
Hygon K100\_AI & PyTorch 2.11.0, DTK 26.04 & Two distinct library paths; 14 timing cells and a scored joint probe. & Before timing: two observation fixes (optional third backend unavailable; probe timing events moved outside the graph). After timing: batch-32 probe scores matched by model name. \\[2pt]
MetaX C500 & PyTorch 2.8.0, MACA 3.7.1 & Two front-end settings, no verified difference on the flipped library path; 14 timing cells. & C500 rented in place of the listed C550. The frozen scorer counts a library difference between settings, but it lies only in kernels outside the flipped path, so no backend difference is reported. \\[2pt]
Iluvatar MR-V100 & PyTorch 2.7.1, CoreX 4.4.0 & One backend; six timing cells. The frozen probe stopped at the event API. & MR-V100 in place of the listed BI-V150. A post hoc probe workaround is reported separately and is not scored as the frozen guard. \\[2pt]
Moore Threads S4000 & PyTorch 2.9.0, MUSA 4.3.6 & Stock failed the numerical gate before the flip; no formal timing. & S4000 in place of the listed S5000. A relaxed-tolerance supplement is appendix-only. \\[2pt]
Ascend 910B2C & PyTorch 2.10.0, CANN 9.0.0 & Compilation stopped before the numerical gate; no formal timing. & 910B2C in place of the listed 910B3; one environment retry with a device adapter. \\\bottomrule
\end{tabularx}
\end{table}

On Hygon, hipBLAS and hipBLASLt ran disjoint GEMM kernels on every smoke-probe shape. At batch~1, against each backend's own control (Fig.~\ref{fig:hygon-transfer}), forcing the split ran 7.4\% faster than stock on ALBERT under hipBLAS and 2.4\% slower under hipBLASLt, and GPT-2 flipped in the same way. At batch~32, ALBERT and ViT-Base both favored splitting under hipBLAS and keeping the fused call under hipBLASLt, where ALBERT's split penalty reached 10.2\%.

The shared Hygon instance did not permit independent verification of GPU exclusivity. Direct launches replaced graph replay because the build rejected events inside a graph. Joint replay agreed with all 11 measured winners across the two batch sizes and also called a direction in all three unresolved batch-1 cells. The four batch-32 scores required matching the suffixed workload names across the recorded timing and probe files.

MetaX C500 accepted two backend names, but the flipped calls used the same library kernel names under both; no resolved pair reversed direction. On Iluvatar MR-V100, splitting removed a standalone library epilogue and all six formally timed cells were faster. The frozen guard could not be run on Iluvatar because the event API was unavailable; a post hoc workaround did not distinguish joint replay from always splitting. Moore Threads failed the stock numerical gate, Ascend stopped during compilation, and Cambricon did not reach the predicate in a pre-smoke check. A further Enflame check was exploratory. None of these four produced a timing result. Appendix~\ref{app:stack-feasibility} records where the checks stopped; none establishes a result on AMD hardware.

%% file: sections/08_threats.tex
\section{Discussion}
\label{sec:threats}

\subsection{Implications for Compiler Maintainers}

After a library upgrade, recompile both programs on the target stack, check numerical agreement, and time complete steps in both capture orders. Profiles then locate the dispatch change.

When retesting every workload is impractical, replay can recommend a program. After a one-off recording, median replay time was 1.48\,s per release versus 83.6\,s for a whole-step retest. Table~\ref{tab:actions} lists the action for each measurement state. Neither retest ordering nor deployment in continuous integration was evaluated.

\begin{table}[tbp]
\centering\small
\caption{Permitted actions by measurement state. A whole-step result, once available, overrides the replay rows.}
\label{tab:actions}
\begin{tabularx}{\linewidth}{@{}>{\raggedright\arraybackslash}p{3.3cm}>{\raggedright\arraybackslash}X@{}}\toprule
State & Action \\\midrule
\multicolumn{2}{@{}l}{\emph{Whole step timed}} \\
Resolved & Use the measured winner; keep both programs as a regression pair. \\[2pt]
Capture orders conflict & Keep the default; record the cell and rerun in fresh processes. \\[2pt]
Unresolved & Keep the default and rerun in fresh processes, whatever the replay predicts. \\[2pt]
\multicolumn{2}{@{}l}{\emph{Replay only, whole step not yet timed}} \\
Replay predicts faster & Switch provisionally, then confirm with a whole-step retest before relying on the change. \\[2pt]
Replay abstains or predicts slower & Keep the default. \\[2pt]
Replay unavailable on the platform & Keep the default and fall back to whole-step timing. \\\bottomrule
\end{tabularx}
\end{table}

\subsection{Threats to Validity}

For internal validity, across the RTX releases, path-normalized wrappers and cached instruction sections matched within each variant, but the binaries loaded by individual processes were not verified. Wrapper sources were unavailable in the H100 archives. Neither occupancy nor the library's internal selection rule was measured. The local $A/A$ controls measure within-process variation; neither their ranges nor the fractions of cells favoring a program are calibrated error rates or population probabilities.

The harness's process check, \texttt{nvidia-smi --query-compute-apps}, lists nothing under WSL2. The archived survey predates the utilization check added in Section~\ref{sec:method-prospective}, and its $A/A$ widths cannot establish GPU exclusivity; the panel tables of Appendix~\ref{app:nvidia-inventory} mark the local RTX records as advisory. These records were retained for RQ2 and RQ3 because every capture carries its own same-process $A/A$ control and all 56 original cells were rerun in fresh processes without a reversed verdict.

For external validity, the hardware panel spans 34 rented NVIDIA variants, whereas the native-pass survey and main guard evaluation ran on a single RTX~5070~Ti under WSL2 with unlocked clocks and synthetic inputs. Apart from the 16 BF16 cells of set N4, all local timing used FP32 SIMT SGEMM paths with TF32 disabled, at batch sizes~1 and~2 except the post hoc batch check. Under BF16 autocast the override still reached 25--49 sites per model. In the BF16 probe recordings under cuBLAS~13.1.1.3, however, $A$ and $B$ left no residual library calls or generated launches in any of the four models, and 15 of 16 cells were unresolved. The recordings cover only these descriptors, not all device work. Numerical agreement on synthetic tensors does not guarantee equivalence on arbitrary inputs. A separate H200 follow-up on another software stack separated changed-kernel time from whole-step time, but did not replicate the native-pass survey.

For construct validity, in the earlier materialization screen of Appendix~\ref{sec:origin}, profiler-based labels resolved far less often whenever external calls changed. A single-step regression on a controlled workload differs from training-to-convergence time.

On the follow-up H200, the same generated MNASNet code was recaptured at 32, 64, 96 and 132 observed SMs in two orders. Its changed Triton launches were slower at 32 SMs in both rounds and faster at the three larger allocations. At 132 SMs the reductions were 4.11\% and 4.18\% for those launches, but the corresponding whole-step estimates were $+0.085\%$ and $-0.591\%$, as Fig.~\ref{fig:nv-h200-slices} shows. Launch matching and between-round details are in Appendix~\ref{sec:nv-h200-slices}.

\begin{figure}[tp]
\centering\includegraphics[width=\linewidth]{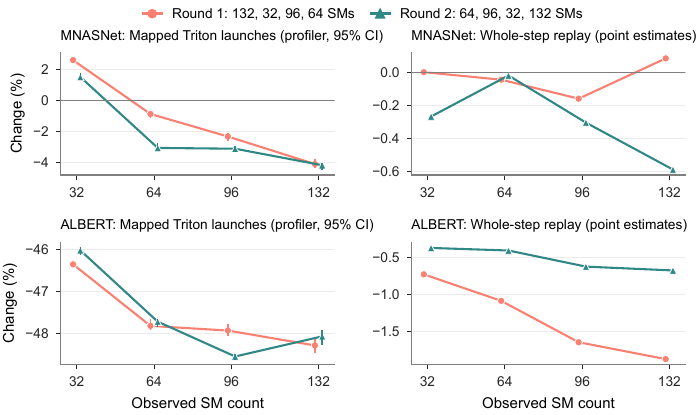}
\caption{Triton and whole-step timings across H200 SM allocations using CUDA Green Contexts~\cite{cuda_green}; scales differ.}
\Description{Markers distinguish the two acquisition orders. MNASNet's changed launches are slower at 32 SMs and faster at the three larger allocations in both rounds; the full-step estimates straddle zero at 132 SMs. ALBERT's changed launches are faster at every allocation, with much smaller changes in whole-step time.}
\label{fig:nv-h200-slices}
\end{figure}

%% file: sections/09_related.tex
\section{Related Work}
\label{sec:related}

\subsection{Where Fusion Is Decided}
TVM combines graph-level decisions with operator code generation~\cite{tvm2018}, and TASO rewrites the graph itself through verified substitutions~\cite{taso2019}. DNNFusion searches for groups of operators to fuse~\cite{dnnfusion2021}; Welder schedules memory access across such groups~\cite{welder2023}. AStitch widens fusion for memory-intensive operators~\cite{astitch2022}, Chimera fuses chains of compute-intensive ones~\cite{chimera2023}, and Hidet exposes the task mapping inside each tensor program~\cite{hidet2023}. Closer to bias placement, Bolt exposes hardware-native epilogues~\cite{bolt2021}, ComFuse folds memory-intensive work into compute kernels~\cite{comfuse2026}, and Korch considers vendor routines alongside generated kernels when mapping a subgraph~\cite{korch2024}. This study starts after two correct lowerings exist and asks whether the bias should stay in generated code or move into the library call.

\subsection{Choosing a GEMM Implementation}
cuBLASLt heuristics~\cite{cublaslt_heuristic}, hardware-aware CUTLASS selection~\cite{cutlass,cutlassselect2026} and SGEMM multiversioning~\cite{fewfitmost2025} address which kernel to run; Stream-K changes how a GEMM is partitioned~\cite{streamk2023}. A schedule search or learned cost model can rank tensor-program implementations~\cite{ansor2020,tlp2023}. None of these choices, by itself, measures the Triton work that disappears when a separate bias addition is replaced by \texttt{addmm}.

\subsection{From Kernel Speed to Step Time}
KernelBench measures the correctness and speed of replacement GPU kernels~\cite{kernelbench2025}. KernelOPT holds external calls fixed while replacing Triton kernels; in 37 of 126 tasks, an isolated speedup above $1.03\times$ did not yield an end-to-end gain~\cite{kernelopt2026}. In the bias rewrite, the external calls themselves change. GPUDiff compares GPU compiler versions to find regressions~\cite{gpudiff2027}; here the compiler version is fixed and a library release or backend is varied. Studies of deep-learning performance problems~\cite{cao2022deepperf} and of false-positive compiler bug reports~\cite{huang_fp_reports} also distinguish a symptom from its diagnosis.

\subsection{What Counts as a Performance Verdict}
Prior work examines the time cost of refactorings~\cite{traini2021refactor} and metamorphic performance relations~\cite{segura2018}; CITADEL transfers issue-derived oracles, including runtime-overhead bounds, to related APIs~\cite{citadel2026}. Setup details that look irrelevant, such as link order and environment size, can reverse a measured speedup~\cite{mytkowicz2009wrongdata}. Timing comparisons therefore repeat runs and report an interval~\cite{georges2007rigorous,kalibera2013rigorous}, together with how the summary was formed~\cite{hoefler2015benchmarking}. Cloud instances add variation between runs and between machines of the same type~\cite{laaber2019cloud}. Stability-based repetition counts~\cite{japke2025muoptime} and controlled benchmark configurations~\cite{stanojevic2026bench} motivate distinguishing a timing difference from measurement variation. Trace selection can reduce the work monitored for regression detection~\cite{tracing2026}; the proposed test instead constructs two replay workloads from the operations that differ and checks the recommendation against complete-step timing.

\subsection{Finding the Comparison to Test}
Model generators such as NNSmith and COMET exercise deep-learning compilers and libraries with valid graphs~\cite{nnsmith2023,comet2023}. Metamorphic compiler testing~\cite{mtdlcomp2022} and generation-based differential library testing~\cite{liu2023genfuzz} follow the same idea. Tzer mutates tensor programs and passes together~\cite{tzer2022}; optimization-aware test generation targets compiler optimizations~\cite{oatest2026}, and Scuzer exercises TVM's scheduling layer~\cite{scuzer2025}. Compiler bug studies document faults for which such tests are needed~\cite{shen2021dlcstudy}.

\subsection{Which Optimization to Keep}
Heureka probes compiler heuristics~\cite{heureka2024}; comparing optimization decisions can help diagnose compiler performance differences~\cite{mplr2023diag}. Dead-code elimination and synchronized behavior checking expose missed optimizations~\cite{dead2022,sbc2025}, while CLower targets redundant memory accesses~\cite{clower2026}. Differential analyses also compare the effects of optimization choices~\cite{unseendelta2026} or detect JIT performance bugs~\cite{jittery2026}. COTest explores optimization configurations to expose bugs~\cite{chen2022compilertest}; CompTuner predicts runtime across flag combinations~\cite{zhu2024autotune}.

%% file: sections/10_conclusion.tex
\section{Conclusion}
\label{sec:conclusion}

ALBERT lost 37 Triton launches on each of 34 rented GPU variants, yet its step slowed on 28. Whether splitting helped depended on the library setting. The panel establishes the variation in rewrite cost, not the guard's accuracy across devices.

On one RTX~5070~Ti, the two-sided guard selected 35 of 36 measured winners among 86 prospective comparisons, versus 20 for library-only replay. Of its four abstentions, three kept the winner. Summing separate library and Triton replays gave the same choices on all 36.

\section*{Data Availability}
The ancillary files accompanying this preprint include the 86 prospective cell-level outcomes, paired replay block summaries and controls, and a Python script that recomputes the guard choices from these summaries without a GPU. Run \texttt{python replay\_guard/check\_guard.py} from the ancillary directory. The records contain block summaries, not individual replay times. The appendices provide additional per-cell results and protocol details. The full journal submission supplement and GPU repro harness are not distributed with this preprint.

\section*{Use of Generative AI}
AI coding assistants were used to help write and run test and benchmark scripts. An AI assistant also helped draft and revise the description of the replay method and edit the manuscript's wording. The authors designed the study, checked the results, and take responsibility for the content. All reported times were measured in the authors' own hardware runs.\label{end:mainbody}

%% file: sections/nvidia_h200_slices.tex
\section{Holding the Generated Launches Fixed on One H200}
\label{sec:nv-h200-slices}
In a separate experiment on one H200, stock $A$ and intervention $B$ were compiled at full allocation. Each graph was recaptured in a CUDA green context at each allocation, and the actual SM count was checked using device-side SM identifiers. The first round requested 132, 32, 96 and 64 SMs; the second reversed that order. All requests yielded distinct counts matching their targets. Each model was compiled independently in each round; its recorded A and B launch sequences matched across rounds, with no recompilation during measurement. This follow-up used PyTorch~2.12.0 and Triton~3.7.0 instead of the panel's PyTorch~2.14.1 and Triton~3.8.0. The two H200 rentals used different physical boards and drivers; this follow-up does not add observations to the 34-GPU panel.

For MNASNet, the direction of the local effect switched between the two lowest measured allocations (Fig.~\ref{fig:nv-h200-slices}). At 32 SMs, the changed launches cost 2.64\% and 1.54\% more in the two rounds; at 64 SMs and above they were faster in both. At 132 SMs the reductions were 4.11\% and 4.18\%. From unrounded values, the primary full-minus-low contrasts in $100R$ were $-6.74$ and $-5.73$ percentage points. Both have the opposite sign to the proposed increase in penalty with SM count. This is a within-board observation for these compiled programs, not a general crossover at 64 SMs. The full-card step changed by $+0.085\%$ and $-0.591\%$: even its point-estimate direction did not repeat.

The inputs and initial model states matched across batches. The ordered Triton calls were reconstructed from the archived forward and backward wrappers, and the within-batch $A/B$ diff was reapplied to normalized function bodies. For MNASNet, the panel wrappers made 264 stock and 252 intervention calls per step; the follow-up wrappers made 213 and 212. Of those, the diff marked 174 and 162 in the panel, but only 65 and 64 in the follow-up. On the intervention side, only nine changed call instances matched across batches by function-body fingerprint when repeated instances were counted with multiplicity. In the backward wrapper, calls whose generated names included either backward convolution or batch normalization fell from 208 stock and 196 intervention calls in the panel to 157 and 156 in the follow-up. The panel's changed-launch set therefore does not carry over to the follow-up. The fingerprints compare generated source only, not machine code or semantic equivalence.

For ALBERT, both batches marked 61 stock and 24 intervention calls as changed, yet none of the 24 intervention calls shared a normalized function-body fingerprint across batches. For each variant, the names and order of all 291 explicit external sites matched across batches: in both, the rewrite reduced the number of \texttt{mm} sites from 153 to 116 and increased \texttt{addmm} sites from 66 to 103. Matching wrapper calls does not guarantee the same library kernels or their durations.

At 132 SMs, its changed launches were about 48\% faster in both rounds, and its whole-step point estimates fell by 1.88\% and 0.67\%. On the earlier H200 the changed subset also got faster, but the step took 13.73\% longer. The two harnesses summarize elapsed time differently. The results from both archives were recomputed with one method: within each block, the mean $B$ event time was divided by the mean $A$ event time, and the median was taken across blocks. This gave $+13.71\%$ on the earlier H200 and $-1.78\%$ and $-0.63\%$ in the follow-up rounds. The summary method does not explain the ALBERT sign change. To locate the discrepancy without mixing elapsed and profiled time, the mapped duration was subtracted from the profiler's own event sum in each slot. At full allocation, the mean paired $B-A$ for these remaining events was $+544.9$\,\micro s in the panel run, versus $-23.1$ and $+35.8$\,\micro s in the two follow-up rounds. The mapped subset saved 42.0, 45.2 and 44.7\,\micro s on the same mean-difference scale. The first profiler summed CUDA device events excluding memory operations; the follow-up summed kernel trace events. Neither remainder identifies individual external GEMMs, and neither is wall-clock step time.

In both batches the rewrite cut Triton launches per step from 182 to 145 while keeping the number of explicit GEMM calls fixed: 37 \texttt{mm} calls became \texttt{addmm}. In the follow-up the profiled kernels per step fell by exactly 37 at every allocation, for example from 691 to 654 or from 624 to 587. On the panel H200 they fell by only one, from 691 to 690, so the intervention side issued 36 additional non-Triton launches per step. The panel profiler also recorded which distinct kernels ran. Three non-Triton kernels appeared only on the intervention side: the large-K SGEMM \texttt{sgemm\_largek\_lds64}, a \texttt{scal\_kernel} templated on cuBLAS transpose parameters, and a cuBLASLt epilogue kernel. No non-Triton kernel appeared only on the stock side. Since the changed Triton subset was faster in all three runs, the multi-kernel library path is a plausible contributor to the original $+13.7\%$ penalty. Without per-call timing, the counts and names cannot say how much of that penalty the library caused or which change between rentals accounts for the different whole-step estimates. The follow-up archived kernel counts but not non-Triton kernel names, and its image did not record the cuBLAS version, whereas the panel pinned \texttt{nvidia-cublas}~13.1.1.3. A graph-level rewrite that hands work to a vendor library thus inherits that library's kernel selection, which Inductor's cost model does not see. Section~\ref{sec:nv-gemm-library} tests this attribution across boards, cuBLAS versions, GEMM backends and Inductor's own \texttt{addmm} pass.

The follow-up recaptured graphs at each allocation inside one process, and the first capture differed from later ones. With the same compiled programs, the first allocation in each round ran 67 more kernels per step for ALBERT, 691 against 624 on the stock side, and one more for MNASNet, 484 against 483. At 132 SMs, ALBERT's stock kernels summed to 4351\,\micro s per step when that allocation came first and 4097\,\micro s when it came last. Allocation and capture order are therefore confounded in Fig.~\ref{fig:nv-h200-slices}. A local rerun on an RTX~5070~Ti, which recaptured the same two compiled ALBERT programs three times in one process, showed the same 67-kernel excess in the first capture only and named it: 66 \texttt{memcpy128} and one \texttt{memcpy32\_post} device copies per step, about 0.44--0.51\,ms, on both the stock and intervention sides. A similar cause is inferred for the excess on the follow-up H200, but cannot be verified because kernel names were not archived. For MNASNet the local estimates also moved between rounds: at 32, 64 and 96 SMs the two rounds' intervals did not overlap, for instance $-0.86\%$ against $-3.06\%$ at 64 SMs, so the within-round intervals understate between-round variation, although every local sign repeated. Whole-step changes for MNASNet were small relative to its $A/A$ controls: the largest $|A/A|$ whole-step change over the eight allocations was 0.589\%, and only one $A/B$ estimate exceeded it, by 0.002 percentage points. This $A/A$ range is descriptive and differs from the eight-block rule of the local RTX study. The small whole-step deltas do not establish a counterpart to the crossover in the profiled launches. For ALBERT all eight whole-step decreases exceeded the largest $|A/A|$ change of 0.18\%.

%% file: sections/nvidia_inventory_appendix.tex
\section{NVIDIA Archive Coverage and Provenance}
\label{app:nvidia-inventory}

For each of 34 rented NVIDIA GPU model variants, one selected, complete batch was recovered from the study's cross-hardware harness, version \texttt{xhw-v1}. The selected batches ended on 17--20 November 2026 UTC. Each passed the audit on its execution host and matched all 20 archived case-result hashes. Each batch has 20 cases: five structural probes, one of them a negative control; seven paired whole-step timings of VGG11-BN, ShuffleNetV2, ViT-Tiny, Llama-small, Mistral-small, ALBERT-base and MNASNet~1.0; two changed-launch decompositions of ALBERT and MNASNet; and six sweep points, giving 680 device--case records: 170 probes, 238 timings, 68 decompositions and 204 sweep points. All 238 timings passed their raw validity checks; the counts are device--case records, not unique models or independent replications. Fig.~\ref{fig:batch-timeline} lists the 34 variants by hardware family: eight Ampere GA10x, two Ampere GA100, ten Ada, four Hopper, eight Blackwell RTX and two Blackwell datacenter boards. Fig.~\ref{fig:hardware-coverage} adds SM counts, ALBERT verdicts, the local and standalone devices, and how far each non-NVIDIA stack got.

An earlier 16-card snapshot is a subset and does not define the denominator. Its A100 and H100 SXM audit fields are blank because of its lookup path; both archives contain passing native audits. Audit acceptance is taken from the execution host. A separate 30-input SM-order report omits four boards and retained an equal-SM merge error, so it is not a clean pooled test. B200 and B300 both expose 148 SMs despite compute capabilities 10.0 and 10.3; H100 PCIe has 114 SMs against 132 on H100 SXM, H200 also has 132 and provides a bandwidth contrast, and H20 has 78. H20 used the same signed \texttt{sshd} exception as GB10. The SFF Ada differs from the standard RTX 4000 Ada, the RTX PRO 6000 was the Server Edition, and A30X replaced the unrun A30 after the A100 penalty was known. Different hosts, drivers, device configurations, and bandwidth prevent these comparisons from isolating the effect of SM count.

Fig.~\ref{fig:batch-timeline} shows all 44 archived batches in time order. For RTX 5080, RTX 5090, L4, RTX A6000, and RTX 2000 Ada, the complete reruns were selected; the stopped originals, with 9, 11, 9, 10 and 18 cases, were not spliced in. An earlier-freeze RTX 5070, run under a one-time exception for a historical endurance probe, and an A40 resumed after a wrapper stop add 40 native-audited cases on other devices of represented models but stay outside the cohort; A10 also resumed after a wrapper failure. Identification runs, strict probes, blocked preflights, bootstrap failures and sessions without recovered timing are excluded.

The standalone GB10 was measured in an ASUS Ascent GX10, an Arm64 unified-memory system that needed a signed exception for unreadable \texttt{sshd} processes; its separately profiled batch passed all 20 cases, seven of them timings, and stays outside the panel. The local Windows/WSL RTX 5070 Ti is not a rental; its second batch passed the structural audit, but its timing is advisory because Windows-wide GPU exclusivity was not established, and the first batch was voided. The same-card Green Context experiment, with eight requested allocations and seven distinct measured SM counts, adds no cards.

%% file: sections/nvidia_arch_geometry_appendix.tex
\section{Fixed-Geometry GEMM Replay by Architecture Group}
\label{nvarch:geomappendix}
Each row of Table~\ref{nvarch:geomgrid} holds the dimensions fixed across all six hardware groups. An entry gives the median across board variants, each weighted equally within its family, followed by board counts with all seven blocks positive / all seven nonpositive / mixed. For example, at $(K,M)=(768,4096)$ the GA10x entry has eight all-positive boards; the Ada entry has three all-positive, six all-nonpositive and one mixed board. A negative group median therefore need not describe every board in that group.
\begin{table}[!h]
\centering\footnotesize\setlength{\tabcolsep}{2pt}
\caption{Isolated FP32 replay at output width 768: median per-call \texttt{addmm} minus \texttt{mm} difference (\micro s) and board counts by architecture group.}
\label{nvarch:geomgrid}
\begin{tabular}{@{}rrcccccc@{}}\toprule
$K$ & $M$ & GA100 (2) & GA10x (8) & Ada (10) & Hopper (4) & BW RTX (8) & BW DC (2) \\ \midrule
128 & 32 & $0.89$ (2/0/0) & $0.16$ (7/0/1) & $0.24$ (10/0/0) & $0.12$ (4/0/0) & $0.18$ (8/0/0) & $1.58$ (2/0/0) \\
128 & 64 & $0.83$ (2/0/0) & $0.19$ (6/2/0) & $0.24$ (10/0/0) & $0.12$ (4/0/0) & $0.20$ (8/0/0) & $1.81$ (2/0/0) \\
128 & 128 & $0.47$ (2/0/0) & $0.67$ (7/1/0) & $0.54$ (9/1/0) & $0.12$ (4/0/0) & $-0.28$ (3/5/0) & $1.90$ (2/0/0) \\
128 & 256 & $0.45$ (2/0/0) & $1.53$ (8/0/0) & $0.22$ (6/3/1) & $0.11$ (4/0/0) & $1.51$ (8/0/0) & $2.25$ (2/0/0) \\
128 & 512 & $2.02$ (2/0/0) & $0.72$ (4/3/1) & $1.02$ (9/1/0) & $0.09$ (3/1/0) & $4.53$ (8/0/0) & $2.29$ (2/0/0) \\
128 & 1024 & $2.48$ (2/0/0) & $5.73$ (8/0/0) & $2.22$ (9/0/1) & $0.10$ (3/1/0) & $1.48$ (7/1/0) & $3.64$ (2/0/0) \\
128 & 2048 & $7.58$ (2/0/0) & $8.27$ (8/0/0) & $4.04$ (10/0/0) & $-1.47$ (2/2/0) & $2.09$ (7/1/0) & $6.00$ (2/0/0) \\
128 & 4096 & $5.00$ (2/0/0) & $17.17$ (7/0/1) & $6.10$ (7/2/1) & $0.05$ (3/0/1) & $1.62$ (8/0/0) & $10.65$ (2/0/0) \\
\midrule
768 & 32 & $0.38$ (1/1/0) & $0.62$ (4/3/1) & $0.65$ (8/1/1) & $3.53$ (4/0/0) & $0.52$ (4/4/0) & $2.41$ (2/0/0) \\
768 & 64 & $1.34$ (1/1/0) & $0.38$ (4/3/1) & $0.80$ (6/4/0) & $12.87$ (4/0/0) & $4.43$ (7/1/0) & $3.44$ (2/0/0) \\
768 & 128 & $1.48$ (1/1/0) & $2.42$ (6/1/1) & $3.41$ (9/0/1) & $14.54$ (4/0/0) & $9.24$ (8/0/0) & $3.01$ (2/0/0) \\
768 & 256 & $-0.07$ (1/1/0) & $0.38$ (5/2/1) & $0.31$ (6/2/2) & $5.26$ (4/0/0) & $9.68$ (8/0/0) & $2.26$ (2/0/0) \\
768 & 512 & $-3.06$ (1/1/0) & $-5.69$ (3/4/1) & $2.12$ (7/1/2) & $7.54$ (4/0/0) & $6.79$ (7/1/0) & $-0.16$ (1/1/0) \\
768 & 1024 & $8.36$ (2/0/0) & $3.35$ (4/3/1) & $9.01$ (8/2/0) & $2.58$ (3/1/0) & $1.10$ (6/2/0) & $4.01$ (2/0/0) \\
768 & 2048 & $39.41$ (2/0/0) & $7.48$ (8/0/0) & $4.71$ (5/1/4) & $-3.77$ (1/2/1) & $1.18$ (8/0/0) & $6.01$ (2/0/0) \\
768 & 4096 & $31.53$ (2/0/0) & $22.01$ (8/0/0) & $-8.74$ (3/6/1) & $-1.08$ (1/2/1) & $1.22$ (6/2/0) & $10.42$ (2/0/0) \\
\bottomrule\end{tabular}
\end{table}

%% file: sections/domestic_appendix.tex
\section{Feasibility Records Without Formal ALBERT Timings}
\label{app:stack-feasibility}
A 910B2C was tested in place of the planned 910B3. Eager FP32 matrix multiplication ran on \texttt{npu:0}; the rental image lacked Triton, and with vendor Triton added in an isolated environment both ALBERT and a native \texttt{addmm}--GELU probe stopped at the \texttt{triton\_key} import in \texttt{torch\_npu}, before the numerical gate. Three additional smoke checks under the same protocol are outside Table~\ref{tab:domestic}: two 910B2 hosts (torch~2.10.0, CANN~9.1.0, \texttt{triton-ascend}~3.2.2; and torch~2.9.0, CANN~8.5.1, \texttt{triton-ascend}~3.2.0) and one 910B4 host (torch~2.10.0, CANN~9.2.1, \texttt{triton-ascend}~3.6.0.post2). On each of these three stacks, the standalone compiled \texttt{addmm}--GELU probe completed with $\max|\Delta|=2.4\times10^{-6}$ against eager, and ALBERT forward graphs compiled where reported, with 21 and 6 Triton kernels on the two 910B2 hosts. ALBERT training then stopped while compiling the backward graph: BiShengHIR rejected fused kernels that needed 1,998,848, 2,523,904 and 2,031,616 bits of on-chip unified buffer against 1,572,864 available. No host completed a verified ALBERT flip or numeric comparison, and none contributed formal timings; the records state \texttt{reachable = none}. These are stack- and workload-specific compilation stops; they are not evidence that the predicate is absent. %

Cambricon, with an MLU target and \texttt{torch\_mlu}, is on the six-vendor list fixed in the frozen non-NVIDIA protocol. It stopped at a pre-smoke acceptance-gate check on an MLU370 with torch~2.5.0 and \texttt{torch\_mlu}~1.24.1 on 2026-11-28, and did not enter Table~\ref{tab:domestic}. In that probe, eager FP32 \texttt{addmm} passed the $\text{rtol}=10^{-4}$ / $\text{atol}=10^{-5}$ reference check against FP64 ($\max|\Delta|=8.6\times10^{-7}$ at $M{=}128$ and $1.6\times10^{-6}$ at $M{=}4096$), a single FP32 product matched exactly, and a small Linear+ReLU Inductor model ran ($\max|\Delta|=0.0$). However, the stack's \texttt{should\_prefer\_unfused\_addmm} predicate checked \texttt{is\_cuda}, which evaluates to \texttt{false} on MLU tensors, leaving the decision unreachable under stock execution; no ALBERT run or timing was performed. %

In an exploratory check outside the frozen six-vendor list on the S60, FP32 matrix multiplication ran on \texttt{gcu:0}, and the vendor source has a predicate that explicitly accepts GCU tensors. In the stock \texttt{torch\_gcu} environment, however, ALBERT training stopped during lowering at \texttt{aten.var\_mean.correction}, before any numeric comparison or timing.

%% file: sections/07_origin_screening.tex
\section{Discovery Screen and Profiler Resolution}
\label{sec:origin}

The GEMM hand-offs were found while screening changes in tensor materialization. The discovery stages used different rewrite sets, with 30 valid hits among 336 pilot rewrite--model--mode trials, 184 among 1,860 expanded trials, and 103 among 992 transformer trials. A trial is valid once it passes the eager comparison, and no pooled hit rate is defined. On 60 separate held-out model--mode pairs, the four routes nominated overlapping candidate IDs: 379 distinct IDs were pooled and 360 passed the numerical gate for triage; these are neither independent models nor confirmed defects.

\begin{table}[tbp]
\centering\small
\caption{Candidate IDs and mechanism nominations by route in the materialization screen.}
\label{tab:funnel}
\begin{tabular}{@{}lrrr@{}}\toprule
Route & Pooled IDs & Eligible & Mechanism nominations \\\midrule
Full rewrite screen & 305 & 286 & 10 \\
Kernel count only & 274 & 256 & 9 \\
Timing only & 90 & 90 & 0 \\
Internal flips & 26 & 26 & 21 \\\bottomrule
\end{tabular}
\end{table}

Shape and dtype were fixed. Triage separated mechanism candidates from layout or algorithm trade-offs and measurement artifacts, blind to the route of surface rewrites; internal interventions reveal their own route. Adding footprint and planner measures to the kernel count admitted 30 extra eligible IDs and one extra mechanism nomination. In Table~\ref{tab:funnel} each route's denominator is its own eligible IDs, and the kernel-count route is a subset of the full rewrite screen; the counts measure neither recall nor speedup. For the \Dtwo{} family the missed match crossed a reshape; locally it removed generated launches on both ViT-Tiny and ALBERT, yet inference was 1.07\% faster on the former and training 1.16\% slower on the latter. The formal rental-panel verdicts are separate (Supplementary Table~S1).

\begin{figure}[tp]
\centering\includegraphics[width=\linewidth]{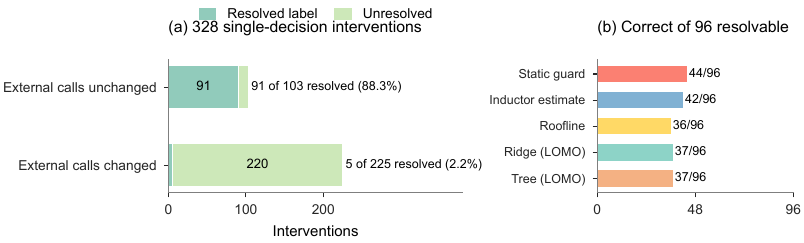}
\caption{Profiler-label resolution (a); predictor accuracy (b), including roofline~\cite{roofline2009}, ridge~\cite{ridge1970} and regression-tree~\cite{cart1984} baselines.}
\Description{Of 103 interventions with unchanged external calls, 91 had resolvable profiler-based labels. Of 225 interventions with changed external calls, only five did. Among the 96 resolvable labels, the static guard predicted 44 correctly, Inductor's estimate 42, roofline 36, and leave-model-out ridge and tree 37 each.}
\label{fig:cost_mismatch}
\end{figure}

Each profiler label comes from seven profiled blocks in alternating \texttt{ABBA}/\texttt{BAAB} order. Per block, $B-A$ and an $A/A$ difference were computed from the summed device times of the launches that differed (all non-Triton activity when an external call changed). The noise floor is the 95th percentile of the seven absolute $A/A$ differences, with a minimum of 0.1\,\micro s. A label is resolvable only if the median $B-A$ exceeds the noise floor in magnitude and its 95\% bootstrap interval (10,000 draws over blocks) excludes zero. Of 328 single-decision interventions from eight models, only 96 had a resolvable profiler-derived direction: 91 with external calls unchanged and only five with them changed (Fig.~\ref{fig:cost_mismatch}). The median $A/A$ noise floor was 0.14\,\micro s in that stratum and 55\,\micro s when external calls changed. Of the 96 directions, the static guard got 44 right, Inductor's estimate 42, roofline 36, and leave-model-out ridge and tree 37 each, with little bearing on library hand-offs.

%% file: sections/appendix_additional_controls.tex
\section{Additional Library and Guard Results}
\label{sec:additional-controls}

Tables~\ref{tab:nv-cublas-versions} and~\ref{tab:nv-h100} give capture-level version-swap results, including the cuBLASLt captures not plotted in Fig.~\ref{fig:dispatch-paths}(b); Table~\ref{tab:rq2-per-model} gives flipped sites and mean ratios behind Fig.~\ref{fig:rq2-landscape}; Tables~\ref{tab:rq3-guard} and~\ref{tab:rq3-errors} detail held-out scores and exceptional probe outcomes. In Table~\ref{tab:nv-cublas-versions} only the cuBLAS wheel changed, and the last column describes the 36 dominant rewritten calls under the cuBLAS backend. In Table~\ref{tab:nv-h100} every capture resolved; the cuBLASLt column mixes positions, including position zero in the reverse-order 13.1 run, and probe values are given as cuBLAS / cuBLASLt. Table~\ref{tab:rq2-per-model} tags each cell F (split win), S (keep win), ! (order conflict) or $\cdot$ (unresolved), with $*$ marking more non-Triton launches on $A$ in either capture; Swin-Tiny failed the stock numerical gate and has no timing. Tags follow Equation~\eqref{eq:range-rule}, not the sign of the mean; flipped sites within one model count as one sample. In Table~\ref{tab:rq3-guard}, A/W/M counts agreement, opposite direction and abstention on resolved cells, UD counts unconfirmed directions on unresolved cells, regret sums step penalties in \micro s, and held-out all-cell regret also uses point estimates for cells without confirmed winners: every unresolved and conflict cell is scored by the sign of its mean step difference over captures. On all 26 resolved cells the verdict direction has the same sign as that mean difference. In both the native split and \Dtwo{}, ``always split'' selects the unfused program and ``always keep'' the program with \texttt{addmm}; for the native split these are $B$ and $A$, for \Dtwo{} they are $A$ and $B$. Table~\ref{tab:rq3-errors} uses F, S and U for faster, slower and unresolved $B$, with $B-A$ in \micro s per step.

\begin{table}[!ht]
\centering\small
\caption{ALBERT step $B/A$ per capture across cuBLAS releases on one RTX~5070~Ti; bold marks a resolved capture.}
\label{tab:nv-cublas-versions}
\begin{tabular}{@{}lccl@{}}\toprule
cuBLAS & cuBLAS backend & cuBLASLt backend & Rewritten calls under cuBLAS \\ \midrule
13.1.1.3 & \textbf{1.0171}, 1.0171 & 1.0011 & $64{\times}64$ CUTLASS + split-K \\
13.4.3.11 & \textbf{1.0164}, 1.0138 & 0.9983 & identical to 13.1 \\
13.8.2.12 & 1.0408, \textbf{1.0403} & 1.0005 & large-K SGEMM + scale + epilogue \\
\bottomrule\end{tabular}
\end{table}

\begin{table}[!ht]
\centering\small
\caption{ALBERT step $B/A$ per capture and isolated library-call probe $B-A$ (\micro s per step) on one H100 SXM.}
\label{tab:nv-h100}
\begin{tabular}{@{}lcccc@{}}\toprule
 & \multicolumn{2}{c}{cuBLAS backend} & & \\ \cmidrule(lr){2-3}
cuBLAS & First capture & Later captures & cuBLASLt backend & Probe \\ \midrule
13.1.1.3 & 1.1338 & 1.0482, 1.0476 & 1.0046, 1.0060, 1.0026 & 511 / 70 \\
13.4.3.11 & 1.1348 & 1.0490 & 1.0044 & 510 / 68 \\
13.8.2.12 & 1.1416 & 1.0528 & 1.0045 & 515 / 69 \\
\bottomrule\end{tabular}
\end{table}

\begin{table}[tbp]
\centering\scriptsize\setlength{\tabcolsep}{4pt}
\caption{Per-model native-split results: flipped sites, median whole-step time of the default program $A$ under cuBLAS~13.1, and mean $B/A$ over both capture positions with verdict tags.}
\label{tab:rq2-per-model}
\begin{tabular}{@{}llrrrrrr@{}}\toprule
Split & Model & Flipped & $A$ (ms) & cuBLAS 13.1 & cuBLAS 13.8 & cuBLASLt 13.1 & cuBLASLt 13.8 \\ \midrule
Eval & \texttt{hf-distilbert} & 18 & 3.26 & 0.9949 ($\cdot$) & \textbf{0.9721} (F$*$) & \textbf{1.0031} (S) & 1.0003 ($\cdot*$) \\
Eval & \texttt{hf-electra-small} & 49 & 1.86 & 0.9985 (!) & \textbf{0.8417} (F) & \textbf{1.0207} (S) & 1.0026 ($\cdot$) \\
Eval & \texttt{hf-gpt2} & 24 & 5.98 & \textbf{0.9836} (F) & 1.0012 ($\cdot$) & 1.0038 ($\cdot$) & 1.0029 ($\cdot$) \\
Eval & \texttt{hf-roberta-base} & 48 & 6.01 & 0.9928 ($\cdot$) & \textbf{0.9585} (F$*$) & 1.0046 ($\cdot$) & 0.9951 ($\cdot*$) \\
Eval & \texttt{hf-vit-base} & 48 & 9.58 & \textbf{0.9617} (F$*$) & \textbf{0.9619} (F$*$) & 0.9993 ($\cdot*$) & 0.9980 ($\cdot*$) \\
Eval & \texttt{timm-deit\_small} & 25 & 4.82 & \textbf{0.9551} (F$*$) & \textbf{0.9713} (F) & 1.0023 ($\cdot*$) & 1.0033 ($\cdot$) \\
Eval & \texttt{timm-mixer\_b16\_224} & 13 & 6.35 & \textbf{0.9805} (F$*$) & \textbf{0.9840} (F$*$) & 1.0026 ($\cdot*$) & 1.0029 ($\cdot*$) \\
Eval & \texttt{timm-vit\_small} & 25 & 4.82 & \textbf{0.9561} (F$*$) & \textbf{0.9717} (F) & 1.0029 ($\cdot*$) & 1.0013 ($\cdot$) \\
\midrule
Dev & \texttt{hf-albert-base} & 49 & 6.21 & \textbf{0.9901} (F) & \textbf{0.9501} (F$*$) & \textbf{1.0084} (S) & 0.9971 ($\cdot*$) \\
Dev & \texttt{hf-bert-base} & 48 & 6.13 & \textbf{0.9930} (F) & \textbf{0.9579} (F$*$) & 1.0055 ($\cdot$) & 0.9943 ($\cdot*$) \\
Dev & \texttt{timm-convnext\_tiny} & 37 & 6.50 & 0.9712 ($\cdot*$) & \textbf{0.9900} (F$*$) & 0.9991 ($\cdot*$) & 1.0000 ($\cdot*$) \\
Dev & \texttt{timm-vit\_tiny} & 25 & 2.70 & 0.9983 (!) & 0.9994 ($\cdot$) & 1.0091 ($\cdot*$) & 0.9991 ($\cdot$) \\
\bottomrule\end{tabular}
\end{table}

\begin{table}[tbp]
\centering\scriptsize\setlength{\tabcolsep}{4.5pt}
\caption{Guard and baseline decisions on held-out and all cells, with summed regret in \micro s.}
\label{tab:rq3-guard}
\begin{tabular}{@{}lrrrrrrr@{}}\toprule
 & \multicolumn{3}{c}{Held out (32 cells)} & \multicolumn{4}{c}{All cells (32 held out + 24 dev)} \\ \cmidrule(lr){2-4}\cmidrule(lr){5-8}
Policy & Act. ok & Regret$_{\text{res}}$ & Regret$_{\text{all}}$ & A / W / M & Act. ok & UD & Regret$_{\text{res}}$ \\ \midrule
\texttt{inductor\_default} & 2/14 & 2573.0 & 2704.8 & 5 / 21 / 0 & 5/26 & 28 & 3365.6 \\
\texttt{always\_keep\_addmm} & 2/14 & 2573.0 & 2704.8 & 7 / 19 / 0 & 7/26 & 28 & 3637.2 \\
\texttt{always\_split} & 12/14 & 50.6 & 337.1 & 19 / 7 / 0 & 19/26 & 28 & 216.7 \\
\texttt{one\_sided\_lib\_probe} & 14/14 & 0.0 & 235.8 & 19 / 3 / 4 & 21/26 & 21 & 166.2 \\
\texttt{two\_sided\_guard} & 14/14 & 0.0 & 46.6 & 22 / 0 / 4 & 24/26 & 20 & 34.0 \\
\bottomrule\end{tabular}
\end{table}

\begin{table}[tbp]
\centering\scriptsize\setlength{\tabcolsep}{4.5pt}
\caption{Retrospective resolved cells where library-only or joint replay did not agree with the whole step. The five library-only losses (all but DistilBERT and ELECTRA-small, where fallback kept the winner) sum to its 166.2\,\micro s of resolved regret.}
\label{tab:rq3-errors}
\begin{tabular}{@{}lllrrrrl@{}}\toprule
Workload & Release & Backend & Whole step & Library & Triton & Joint & Lib. / joint \\ \midrule
\Dtwo{} ViT-Tiny & 13.1.1.3 & cuBLAS & $-18.5$ (F) & $+30.7$ (S) & $-34.2$ (F) & $-0.6$ (U) & wrong / miss \\
\Dtwo{} ViT-Tiny & 13.8.2.12 & cuBLAS & $-15.5$ (F) & $+35.1$ (S) & $-31.9$ (F) & $-4.4$ (U) & wrong / miss \\
\Dtwo{} ViT-Tiny & 13.1.1.3 & cuBLASLt & $-35.2$ (F) & $+1.1$ (U) & $-34.2$ (F) & $-32.5$ (F) & miss / agree \\
\Dtwo{} ViT-Tiny & 13.8.2.12 & cuBLASLt & $-44.9$ (F) & $+1.5$ (U) & $-32.0$ (F) & $-31.7$ (F) & miss / agree \\
Native ALBERT & 13.1.1.3 & cuBLASLt & $+52.1$ (S) & $-16.4$ (F) & $+48.1$ (S) & $+32.4$ (S) & wrong / agree \\
Native DistilBERT & 13.1.1.3 & cuBLASLt & $+9.7$ (S) & $-3.7$ (U) & $+17.8$ (S) & $+14.9$ (U) & miss / miss \\
Native ELECTRA-small & 13.1.1.3 & cuBLASLt & $+40.9$ (S) & $-11.4$ (U) & $+37.9$ (S) & $+34.8$ (U) & miss / miss \\
\bottomrule\end{tabular}
\end{table}

%% file: sections/appendix_cell_records.tex
\section{Per-Cell Guard Records}
\label{app:cell-records}

Table~\ref{tab:cells-retro} lists every retrospective cell and Table~\ref{tab:cells-prosp} every prospective cell behind the guard scores of Section~\ref{sec:rq3} and Fig.~\ref{fig:rq3-guard}. $A$ is the default program and $B$ the candidate: $B$ splits retained \texttt{addmm} calls in \emph{split} cells and folds separated bias additions into \texttt{addmm} in \Dtwo{} cells. \emph{Capt.} gives the range-rule verdict at each capture position, ordered first- then later-in-process (F faster, S slower, U unresolved $B$). The four archived \Dtwo{} \emph{Lt} cells had one capture. \emph{Step} is the mean whole-step difference $B-A$ over captures, in \micro s per step. It is a point estimate even where the verdict is U or conflict. \emph{Lib.}, \emph{Triton} and \emph{Joint} are the median replay differences $B-A$ in \micro s of the library-only, Triton-only and joint replays. A pick is the program the probe selects, and $\dagger$ marks a fallback to $A$ after an unresolved replay. On resolved cells \checkmark\ marks the measured winner and $\times$ the loser, while unresolved and conflict cells carry no mark. \emph{Lt} denotes the cuBLASLt backend setting. Within each split or set, rows are sorted by intervention kind, workload, release and backend.

The 56 retrospective cells are the native-pass survey and the \Dtwo{} cells scored in Section~\ref{sec:rq3}. Here the 24 development cells were available while the rule was written, and the 32 evaluation cells were held out only from probing after their whole-step outcomes were known (Section~\ref{sec:replay-guard}). The 86 prospective cells come from the four sets N1--N4 of Section~\ref{sec:method-prospective}, timed after the rule and the scorer were frozen (with the ten previously touched N1 cells re-timed).

{\scriptsize\setlength{\tabcolsep}{2.6pt}
\begin{longtable}{@{}lllllcrrrrll@{}}
\caption{Retrospective cells: capture verdicts, whole-step and replay differences, and probe choices.}\label{tab:cells-retro}\\
\toprule
Split & Model & Kind & Rel. & Backend & Capt. & Step & Lib. & Triton & Joint & Lib. pick & Joint pick \\
\midrule
\endfirsthead
\multicolumn{12}{@{}l}{\emph{Table~\ref{tab:cells-retro} continued}}\\
\toprule
Split & Model & Kind & Rel. & Backend & Capt. & Step & Lib. & Triton & Joint & Lib. pick & Joint pick \\
\midrule
\endhead
\bottomrule
\endfoot
Eval & \texttt{hf-distilbert} & split & 13.1 & cuBLAS & U/U & $-10.4$ & $-43.0$ & ${+}17.8$ & $-21.4$ & B & B \\
Eval & \texttt{hf-distilbert} & split & 13.1 & Lt & U/S & ${+}9.7$ & $-3.7$ & ${+}17.8$ & ${+}14.9$ & A$^{\dagger}$ \checkmark & A$^{\dagger}$ \checkmark \\
Eval & \texttt{hf-distilbert} & split & 13.8 & cuBLAS & F/U & $-85.4$ & $-120.9$ & ${+}15.7$ & $-105.1$ & B \checkmark & B \checkmark \\
Eval & \texttt{hf-distilbert} & split & 13.8 & Lt & U/U & ${+}1.7$ & $-28.1$ & ${+}15.7$ & $-12.5$ & B & A$^{\dagger}$ \\
Eval & \texttt{hf-electra-small} & split & 13.1 & cuBLAS & F/S & $-3.1$ & $-135.0$ & ${+}37.9$ & $-71.8$ & B & B \\
Eval & \texttt{hf-electra-small} & split & 13.1 & Lt & U/S & ${+}40.9$ & $-11.4$ & ${+}37.9$ & ${+}34.8$ & A$^{\dagger}$ \checkmark & A$^{\dagger}$ \checkmark \\
Eval & \texttt{hf-electra-small} & split & 13.8 & cuBLAS & F/F & $-350.0$ & $-566.2$ & ${+}35.5$ & $-505.3$ & B \checkmark & B \checkmark \\
Eval & \texttt{hf-electra-small} & split & 13.8 & Lt & U/U & ${+}12.6$ & $-43.8$ & ${+}35.5$ & $-2.8$ & A$^{\dagger}$ & A$^{\dagger}$ \\
Eval & \texttt{hf-gpt2} & split & 13.1 & cuBLAS & U/F & $-99.2$ & $-168.3$ & ${+}29.8$ & $-137.7$ & B \checkmark & B \checkmark \\
Eval & \texttt{hf-gpt2} & split & 13.1 & Lt & U/U & ${+}22.0$ & $-8.6$ & ${+}29.8$ & ${+}23.0$ & B & A \\
Eval & \texttt{hf-gpt2} & split & 13.8 & cuBLAS & U/U & ${+}115.4$ & $-22.7$ & ${+}29.9$ & ${+}4.5$ & B & A$^{\dagger}$ \\
Eval & \texttt{hf-gpt2} & split & 13.8 & Lt & U/U & ${+}19.6$ & $-9.5$ & ${+}29.9$ & ${+}17.3$ & A$^{\dagger}$ & A \\
Eval & \texttt{hf-roberta-base} & split & 13.1 & cuBLAS & U/U & $-42.4$ & $-132.8$ & ${+}47.8$ & $-84.2$ & B & B \\
Eval & \texttt{hf-roberta-base} & split & 13.1 & Lt & U/U & ${+}23.7$ & $-32.3$ & ${+}47.8$ & ${+}14.3$ & B & A \\
Eval & \texttt{hf-roberta-base} & split & 13.8 & cuBLAS & F/F & $-268.2$ & $-331.2$ & ${+}47.2$ & $-282.1$ & B \checkmark & B \checkmark \\
Eval & \texttt{hf-roberta-base} & split & 13.8 & Lt & U/U & $-29.3$ & $-74.5$ & ${+}47.2$ & $-25.7$ & B & B \\
Eval & \texttt{hf-vit-base} & split & 13.1 & cuBLAS & F/F & $-373.2$ & $-375.8$ & ${+}61.7$ & $-311.6$ & B \checkmark & B \checkmark \\
Eval & \texttt{hf-vit-base} & split & 13.1 & Lt & U/U & $-9.9$ & $-104.0$ & ${+}61.7$ & ${+}113.2$ & A$^{\dagger}$ & A$^{\dagger}$ \\
Eval & \texttt{hf-vit-base} & split & 13.8 & cuBLAS & F/U & $-396.7$ & $-386.4$ & ${+}58.5$ & $-330.3$ & B \checkmark & B \checkmark \\
Eval & \texttt{hf-vit-base} & split & 13.8 & Lt & U/U & $-36.7$ & $-54.0$ & ${+}58.5$ & ${+}13.2$ & B & A$^{\dagger}$ \\
Eval & \texttt{timm-deit\_small} & split & 13.1 & cuBLAS & U/F & $-209.3$ & $-237.8$ & ${+}25.6$ & $-210.0$ & B \checkmark & B \checkmark \\
Eval & \texttt{timm-deit\_small} & split & 13.1 & Lt & U/U & ${+}11.1$ & $-15.1$ & ${+}25.6$ & ${+}9.6$ & B & A \\
Eval & \texttt{timm-deit\_small} & split & 13.8 & cuBLAS & F/F & $-132.1$ & $-145.1$ & ${+}26.7$ & $-117.4$ & B \checkmark & B \checkmark \\
Eval & \texttt{timm-deit\_small} & split & 13.8 & Lt & U/U & ${+}17.8$ & $-11.9$ & ${+}26.7$ & ${+}16.7$ & B & A \\
Eval & \texttt{timm-mixer\_b16\_224} & split & 13.1 & cuBLAS & F/F & $-129.4$ & $-129.1$ & ${+}22.6$ & $-107.3$ & B \checkmark & B \checkmark \\
Eval & \texttt{timm-mixer\_b16\_224} & split & 13.1 & Lt & U/U & ${+}9.2$ & ${+}11.5$ & ${+}22.6$ & ${+}31.7$ & A$^{\dagger}$ & A \\
Eval & \texttt{timm-mixer\_b16\_224} & split & 13.8 & cuBLAS & F/F & $-191.0$ & $-130.2$ & ${+}22.5$ & $-110.4$ & B \checkmark & B \checkmark \\
Eval & \texttt{timm-mixer\_b16\_224} & split & 13.8 & Lt & U/U & ${+}19.4$ & ${+}9.2$ & ${+}22.5$ & ${+}32.4$ & A$^{\dagger}$ & A \\
Eval & \texttt{timm-vit\_small} & split & 13.1 & cuBLAS & F/F & $-206.1$ & $-230.6$ & ${+}25.5$ & $-216.1$ & B \checkmark & B \checkmark \\
Eval & \texttt{timm-vit\_small} & split & 13.1 & Lt & U/U & ${+}24.0$ & $-15.9$ & ${+}25.5$ & ${+}9.9$ & B & A \\
Eval & \texttt{timm-vit\_small} & split & 13.8 & cuBLAS & U/F & $-132.4$ & $-156.8$ & ${+}27.2$ & $-126.2$ & B \checkmark & B \checkmark \\
Eval & \texttt{timm-vit\_small} & split & 13.8 & Lt & U/U & ${+}10.2$ & $-11.1$ & ${+}27.2$ & ${+}16.8$ & B & A \\
Dev & \texttt{hf-albert-base} & \Dtwo{} & 13.1 & cuBLAS & S/U & ${+}124.5$ & ${+}125.3$ & $-42.4$ & ${+}84.6$ & A \checkmark & A \checkmark \\
Dev & \texttt{hf-albert-base} & \Dtwo{} & 13.1 & Lt & U & ${+}1.6$ & ${+}13.8$ & $-42.4$ & $-27.6$ & A & B \\
Dev & \texttt{hf-albert-base} & \Dtwo{} & 13.8 & cuBLAS & U/S & ${+}261.2$ & ${+}296.8$ & $-40.1$ & ${+}251.5$ & A \checkmark & A \checkmark \\
Dev & \texttt{hf-albert-base} & \Dtwo{} & 13.8 & Lt & U & ${+}14.1$ & ${+}73.7$ & $-40.1$ & ${+}30.0$ & A & A \\
Dev & \texttt{timm-vit\_tiny} & \Dtwo{}, inf. & 13.1 & cuBLAS & F/F & $-18.5$ & ${+}30.7$ & $-34.2$ & $-0.6$ & A $\times$ & A$^{\dagger}$ $\times$ \\
Dev & \texttt{timm-vit\_tiny} & \Dtwo{}, inf. & 13.1 & Lt & F & $-35.1$ & ${+}1.1$ & $-34.2$ & $-32.5$ & A$^{\dagger}$ $\times$ & B \checkmark \\
Dev & \texttt{timm-vit\_tiny} & \Dtwo{}, inf. & 13.8 & cuBLAS & U/F & $-15.5$ & ${+}35.1$ & $-31.9$ & $-4.4$ & A $\times$ & A$^{\dagger}$ $\times$ \\
Dev & \texttt{timm-vit\_tiny} & \Dtwo{}, inf. & 13.8 & Lt & F & $-44.9$ & ${+}1.5$ & $-31.9$ & $-31.7$ & A$^{\dagger}$ $\times$ & B \checkmark \\
Dev & \texttt{hf-albert-base} & split & 13.1 & cuBLAS & U/F & $-53.5$ & $-129.0$ & ${+}48.1$ & $-81.4$ & B \checkmark & B \checkmark \\
Dev & \texttt{hf-albert-base} & split & 13.1 & Lt & U/S & ${+}52.1$ & $-16.4$ & ${+}48.1$ & ${+}32.4$ & B $\times$ & A \checkmark \\
Dev & \texttt{hf-albert-base} & split & 13.8 & cuBLAS & F/F & $-288.4$ & $-345.7$ & ${+}47.2$ & $-297.7$ & B \checkmark & B \checkmark \\
Dev & \texttt{hf-albert-base} & split & 13.8 & Lt & U/U & $-27.0$ & $-79.7$ & ${+}47.2$ & $-30.4$ & B & B \\
Dev & \texttt{hf-bert-base} & split & 13.1 & cuBLAS & U/F & $-39.4$ & $-130.9$ & ${+}47.5$ & $-82.0$ & B \checkmark & B \checkmark \\
Dev & \texttt{hf-bert-base} & split & 13.1 & Lt & U/U & ${+}33.8$ & $-10.0$ & ${+}47.5$ & ${+}38.8$ & B & A \\
Dev & \texttt{hf-bert-base} & split & 13.8 & cuBLAS & F/F & $-260.9$ & $-339.2$ & ${+}47.1$ & $-289.5$ & B \checkmark & B \checkmark \\
Dev & \texttt{hf-bert-base} & split & 13.8 & Lt & U/U & $-48.3$ & $-80.1$ & ${+}47.1$ & $-32.8$ & B & B \\
Dev & \texttt{timm-convnext\_tiny} & split & 13.1 & cuBLAS & U/U & $-182.4$ & $-199.1$ & ${+}31.0$ & $-173.9$ & B & B \\
Dev & \texttt{timm-convnext\_tiny} & split & 13.1 & Lt & U/U & $-4.9$ & $-53.7$ & ${+}31.0$ & $-26.0$ & B & B \\
Dev & \texttt{timm-convnext\_tiny} & split & 13.8 & cuBLAS & U/F & $-36.5$ & $-108.2$ & ${+}30.8$ & $-84.5$ & B \checkmark & B \checkmark \\
Dev & \texttt{timm-convnext\_tiny} & split & 13.8 & Lt & U/U & ${+}2.8$ & $-34.7$ & ${+}30.8$ & $-5.7$ & B & A$^{\dagger}$ \\
Dev & \texttt{timm-vit\_tiny} & split & 13.1 & cuBLAS & F/S & $-4.1$ & $-100.2$ & ${+}18.4$ & $-82.0$ & B & B \\
Dev & \texttt{timm-vit\_tiny} & split & 13.1 & Lt & U/U & ${+}29.4$ & $-0.3$ & ${+}18.4$ & ${+}12.5$ & A$^{\dagger}$ & A$^{\dagger}$ \\
Dev & \texttt{timm-vit\_tiny} & split & 13.8 & cuBLAS & U/U & ${+}4.2$ & $-90.1$ & ${+}19.5$ & $-77.0$ & B & B \\
Dev & \texttt{timm-vit\_tiny} & split & 13.8 & Lt & U/U & ${+}4.0$ & $-15.5$ & ${+}19.5$ & ${+}23.5$ & A$^{\dagger}$ & A$^{\dagger}$ \\
\end{longtable}}

{\scriptsize\setlength{\tabcolsep}{2.6pt}
\begin{longtable}{@{}lllllcrrrrll@{}}
\caption{Prospective cells of sets N1--N4: capture verdicts, whole-step and replay differences, and probe choices.}\label{tab:cells-prosp}\\
\toprule
Set & Model & Kind & Rel. & Backend & Capt. & Step & Lib. & Triton & Joint & Lib. pick & Guard pick \\
\midrule
\endfirsthead
\multicolumn{12}{@{}l}{\emph{Table~\ref{tab:cells-prosp} continued}}\\
\toprule
Set & Model & Kind & Rel. & Backend & Capt. & Step & Lib. & Triton & Joint & Lib. pick & Guard pick \\
\midrule
\endhead
\bottomrule
\endfoot
N1 & \texttt{hf-albert-base} & \Dtwo{} & 13.4 & cuBLAS & S/S & ${+}90.7$ & ${+}108.8$ & $-41.1$ & ${+}67.9$ & A \checkmark & A \checkmark \\
N1 & \texttt{hf-albert-base} & \Dtwo{} & 13.4 & Lt & U/U & $-47.1$ & $-3.7$ & $-41.1$ & $-45.3$ & B & B \\
N1 & \texttt{timm-vit\_tiny} & \Dtwo{}, inf. & 13.4 & cuBLAS & F/F & $-26.2$ & ${+}25.9$ & $-35.0$ & $-10.8$ & A $\times$ & B \checkmark \\
N1 & \texttt{timm-vit\_tiny} & \Dtwo{}, inf. & 13.4 & Lt & F/F & $-33.2$ & ${+}6.1$ & $-35.0$ & $-29.4$ & A$^{\dagger}$ $\times$ & B \checkmark \\
N1 & \texttt{hf-albert-base} & split & 13.4 & cuBLAS & U/U & $-55.2$ & $-120.2$ & ${+}51.1$ & $-66.8$ & B & B \\
N1 & \texttt{hf-albert-base} & split & 13.4 & Lt & U/U & ${+}48.9$ & $-16.5$ & ${+}51.1$ & ${+}36.8$ & B & A \\
N1 & \texttt{hf-bert-base} & split & 13.4 & cuBLAS & U/U & $-67.5$ & $-132.0$ & ${+}49.5$ & $-79.3$ & B & B \\
N1 & \texttt{hf-bert-base} & split & 13.4 & Lt & U/U & ${+}99.7$ & $-24.4$ & ${+}49.5$ & ${+}26.5$ & B & A \\
N1 & \texttt{hf-distilbert} & split & 13.4 & cuBLAS & U/U & $-39.1$ & $-45.6$ & ${+}18.9$ & $-26.7$ & B & B \\
N1 & \texttt{hf-distilbert} & split & 13.4 & Lt & U/U & $-20.9$ & $-8.7$ & ${+}18.9$ & ${+}8.8$ & A$^{\dagger}$ & A \\
N1 & \texttt{hf-electra-small} & split & 13.4 & cuBLAS & F/S & ${+}8.1$ & $-101.2$ & ${+}31.6$ & $-78.2$ & B & B \\
N1 & \texttt{hf-electra-small} & split & 13.4 & Lt & U/U & ${+}70.8$ & $-19.1$ & ${+}31.6$ & $-7.5$ & A$^{\dagger}$ & A$^{\dagger}$ \\
N1 & \texttt{hf-gpt2} & split & 13.4 & cuBLAS & U/U & $-78.7$ & $-174.1$ & ${+}28.6$ & $-148.9$ & B & B \\
N1 & \texttt{hf-gpt2} & split & 13.4 & Lt & U/U & ${+}24.0$ & $-5.2$ & ${+}28.6$ & ${+}24.0$ & A$^{\dagger}$ & A \\
N1 & \texttt{hf-roberta-base} & split & 13.4 & cuBLAS & F/U & $-43.9$ & $-116.0$ & ${+}51.5$ & $-64.8$ & B \checkmark & B \checkmark \\
N1 & \texttt{hf-roberta-base} & split & 13.4 & Lt & S/U & ${+}60.1$ & $-4.6$ & ${+}51.5$ & ${+}48.3$ & A$^{\dagger}$ \checkmark & A \checkmark \\
N1 & \texttt{hf-vit-base} & split & 13.4 & cuBLAS & F/F & $-361.5$ & $-477.1$ & ${+}62.6$ & $-429.7$ & B \checkmark & B \checkmark \\
N1 & \texttt{hf-vit-base} & split & 13.4 & Lt & U/U & $-12.5$ & $-66.5$ & ${+}62.6$ & ${+}23.8$ & A$^{\dagger}$ & A$^{\dagger}$ \\
N1 & \texttt{timm-convnext\_tiny} & split & 13.4 & cuBLAS & U/U & $-153.5$ & $-199.6$ & ${+}31.7$ & $-169.7$ & B & B \\
N1 & \texttt{timm-convnext\_tiny} & split & 13.4 & Lt & U/U & ${+}32.8$ & $-39.4$ & ${+}31.7$ & $-10.2$ & B & B \\
N1 & \texttt{timm-deit\_small} & split & 13.4 & cuBLAS & F/F & $-273.4$ & $-252.5$ & ${+}28.2$ & $-215.5$ & B \checkmark & B \checkmark \\
N1 & \texttt{timm-deit\_small} & split & 13.4 & Lt & U/U & ${+}4.6$ & $-17.0$ & ${+}28.2$ & ${+}12.9$ & B & A \\
N1 & \texttt{timm-mixer\_b16\_224} & split & 13.4 & cuBLAS & F/U & $-112.1$ & $-127.3$ & ${+}19.0$ & $-107.8$ & B \checkmark & B \checkmark \\
N1 & \texttt{timm-mixer\_b16\_224} & split & 13.4 & Lt & U/U & ${+}26.0$ & ${+}11.6$ & ${+}19.0$ & ${+}30.8$ & A & A \\
N1 & \texttt{timm-vit\_small} & split & 13.4 & cuBLAS & F/F & $-253.9$ & $-253.3$ & ${+}27.9$ & $-226.4$ & B \checkmark & B \checkmark \\
N1 & \texttt{timm-vit\_small} & split & 13.4 & Lt & U/U & $-1.1$ & $-18.1$ & ${+}27.9$ & ${+}12.6$ & B & A \\
N1 & \texttt{timm-vit\_tiny} & split & 13.4 & cuBLAS & U/U & ${+}6.2$ & $-98.6$ & ${+}18.9$ & $-104.0$ & B & B \\
N1 & \texttt{timm-vit\_tiny} & split & 13.4 & Lt & U/U & ${+}8.8$ & $-1.5$ & ${+}18.9$ & ${+}8.0$ & A$^{\dagger}$ & A$^{\dagger}$ \\
N2 & \texttt{timm-deit\_small} & split, inf. & 13.1 & cuBLAS & U/U & $-37.2$ & $-82.8$ & ${+}41.5$ & $-47.1$ & B & B \\
N2 & \texttt{timm-deit\_small} & split, inf. & 13.1 & Lt & U/U & ${+}22.7$ & $-4.0$ & ${+}41.5$ & ${+}36.7$ & A$^{\dagger}$ & A \\
N2 & \texttt{timm-deit\_small} & split, inf. & 13.4 & cuBLAS & F/F & $-38.1$ & $-82.9$ & ${+}42.5$ & $-44.0$ & B \checkmark & B \checkmark \\
N2 & \texttt{timm-deit\_small} & split, inf. & 13.4 & Lt & U/U & ${+}36.6$ & $-8.6$ & ${+}42.5$ & ${+}32.3$ & B & A \\
N2 & \texttt{timm-deit\_small} & split, inf. & 13.8 & cuBLAS & U/U & ${+}45.9$ & $-50.2$ & ${+}41.8$ & $-15.1$ & B & A$^{\dagger}$ \\
N2 & \texttt{timm-deit\_small} & split, inf. & 13.8 & Lt & S/U & ${+}40.5$ & $-23.2$ & ${+}41.8$ & ${+}17.6$ & B $\times$ & A \checkmark \\
N2 & \texttt{timm-vit\_small} & split, inf. & 13.1 & cuBLAS & U/F & $-40.4$ & $-84.2$ & ${+}42.6$ & $-45.4$ & B \checkmark & B \checkmark \\
N2 & \texttt{timm-vit\_small} & split, inf. & 13.1 & Lt & U/S & ${+}47.7$ & $-4.1$ & ${+}42.6$ & ${+}36.3$ & A$^{\dagger}$ \checkmark & A \checkmark \\
N2 & \texttt{timm-vit\_small} & split, inf. & 13.4 & cuBLAS & U/U & $-32.5$ & $-83.1$ & ${+}44.2$ & $-44.5$ & B & B \\
N2 & \texttt{timm-vit\_small} & split, inf. & 13.4 & Lt & U/S & ${+}33.1$ & $-6.7$ & ${+}44.2$ & ${+}32.9$ & A$^{\dagger}$ \checkmark & A \checkmark \\
N2 & \texttt{timm-vit\_small} & split, inf. & 13.8 & cuBLAS & U/U & $-2.0$ & $-53.9$ & ${+}41.6$ & $-13.9$ & B & A$^{\dagger}$ \\
N2 & \texttt{timm-vit\_small} & split, inf. & 13.8 & Lt & U/U & ${+}38.1$ & $-24.0$ & ${+}41.6$ & ${+}16.9$ & B & A \\
N2 & \texttt{timm-vit\_tiny} & split, inf. & 13.1 & cuBLAS & S/S & ${+}26.8$ & $-34.2$ & ${+}36.8$ & ${+}3.1$ & B $\times$ & A$^{\dagger}$ \checkmark \\
N2 & \texttt{timm-vit\_tiny} & split, inf. & 13.1 & Lt & S/S & ${+}28.2$ & $-10.6$ & ${+}36.8$ & ${+}24.4$ & B $\times$ & A \checkmark \\
N2 & \texttt{timm-vit\_tiny} & split, inf. & 13.4 & cuBLAS & S/S & ${+}28.0$ & $-32.5$ & ${+}37.3$ & $-3.5$ & B $\times$ & A$^{\dagger}$ \checkmark \\
N2 & \texttt{timm-vit\_tiny} & split, inf. & 13.4 & Lt & S/S & ${+}28.9$ & $-5.6$ & ${+}37.3$ & ${+}26.4$ & A$^{\dagger}$ \checkmark & A \checkmark \\
N2 & \texttt{timm-vit\_tiny} & split, inf. & 13.8 & cuBLAS & S/S & ${+}24.3$ & $-43.3$ & ${+}36.8$ & $-2.2$ & B $\times$ & A$^{\dagger}$ \checkmark \\
N2 & \texttt{timm-vit\_tiny} & split, inf. & 13.8 & Lt & S/S & ${+}26.2$ & $-9.9$ & ${+}36.8$ & ${+}24.7$ & A$^{\dagger}$ \checkmark & A \checkmark \\
N3 & \texttt{hf-bert-base} & \Dtwo{} & 13.1 & cuBLAS & U/U & ${+}91.5$ & ${+}147.4$ & $-31.0$ & ${+}116.5$ & A & A \\
N3 & \texttt{hf-bert-base} & \Dtwo{} & 13.1 & Lt & U/U & $-22.9$ & ${+}61.8$ & $-31.0$ & ${+}31.2$ & A & A \\
N3 & \texttt{hf-bert-base} & \Dtwo{} & 13.4 & cuBLAS & U/U & ${+}47.4$ & ${+}133.7$ & $-31.5$ & ${+}102.1$ & A & A \\
N3 & \texttt{hf-bert-base} & \Dtwo{} & 13.4 & Lt & U/U & $-24.8$ & ${+}21.4$ & $-31.5$ & $-11.1$ & A & B \\
N3 & \texttt{hf-bert-base} & \Dtwo{} & 13.8 & cuBLAS & S/U & ${+}222.5$ & ${+}238.0$ & $-35.5$ & ${+}203.7$ & A \checkmark & A \checkmark \\
N3 & \texttt{hf-bert-base} & \Dtwo{} & 13.8 & Lt & U/U & ${+}75.4$ & ${+}40.8$ & $-35.5$ & ${+}2.8$ & A & A$^{\dagger}$ \\
N3 & \texttt{timm-deit\_small} & \Dtwo{}, inf. & 13.1 & cuBLAS & S/S & ${+}37.8$ & ${+}73.3$ & $-42.9$ & ${+}31.7$ & A \checkmark & A \checkmark \\
N3 & \texttt{timm-deit\_small} & \Dtwo{}, inf. & 13.1 & Lt & F/U & $-24.9$ & ${+}0.9$ & $-42.9$ & $-41.6$ & A$^{\dagger}$ $\times$ & B \checkmark \\
N3 & \texttt{timm-deit\_small} & \Dtwo{}, inf. & 13.4 & cuBLAS & S/S & ${+}43.2$ & ${+}72.1$ & $-41.9$ & ${+}32.6$ & A \checkmark & A \checkmark \\
N3 & \texttt{timm-deit\_small} & \Dtwo{}, inf. & 13.4 & Lt & F/F & $-31.4$ & $-1.0$ & $-41.9$ & $-42.4$ & A$^{\dagger}$ $\times$ & B \checkmark \\
N3 & \texttt{timm-deit\_small} & \Dtwo{}, inf. & 13.8 & cuBLAS & U/U & ${+}10.4$ & ${+}33.5$ & $-42.4$ & $-6.7$ & A & A$^{\dagger}$ \\
N3 & \texttt{timm-deit\_small} & \Dtwo{}, inf. & 13.8 & Lt & F/F & $-29.7$ & ${+}1.1$ & $-42.4$ & $-38.8$ & A$^{\dagger}$ $\times$ & B \checkmark \\
N3 & \texttt{hf-distilbert} & \Dtwo{} & 13.1 & cuBLAS & S/S & ${+}21.1$ & ${+}43.4$ & $-11.8$ & ${+}30.6$ & A \checkmark & A \checkmark \\
N3 & \texttt{hf-distilbert} & \Dtwo{} & 13.1 & Lt & U/U & $-5.6$ & ${+}8.5$ & $-11.8$ & $-3.7$ & A & B \\
N3 & \texttt{hf-distilbert} & \Dtwo{} & 13.4 & cuBLAS & S/U & ${+}16.6$ & ${+}44.1$ & $-12.0$ & ${+}31.0$ & A \checkmark & A \checkmark \\
N3 & \texttt{hf-distilbert} & \Dtwo{} & 13.4 & Lt & F/F & $-12.7$ & ${+}4.6$ & $-12.0$ & $-7.4$ & A $\times$ & B \checkmark \\
N3 & \texttt{hf-distilbert} & \Dtwo{} & 13.8 & cuBLAS & S/S & ${+}63.8$ & ${+}78.5$ & $-13.4$ & ${+}69.2$ & A \checkmark & A \checkmark \\
N3 & \texttt{hf-distilbert} & \Dtwo{} & 13.8 & Lt & U/U & ${+}0.7$ & ${+}18.8$ & $-13.4$ & ${+}4.3$ & A & A$^{\dagger}$ \\
N3 & \texttt{hf-electra-small} & \Dtwo{} & 13.1 & cuBLAS & F/F & $-34.4$ & ${+}4.7$ & $-32.8$ & $-28.1$ & A $\times$ & B \checkmark \\
N3 & \texttt{hf-electra-small} & \Dtwo{} & 13.1 & Lt & F/F & $-31.0$ & ${+}4.1$ & $-32.8$ & $-28.1$ & A $\times$ & B \checkmark \\
N3 & \texttt{hf-electra-small} & \Dtwo{} & 13.4 & cuBLAS & F/F & $-47.8$ & ${+}4.2$ & $-29.1$ & $-25.0$ & A$^{\dagger}$ $\times$ & B \checkmark \\
N3 & \texttt{hf-electra-small} & \Dtwo{} & 13.4 & Lt & F/U & $-44.5$ & ${+}3.9$ & $-29.1$ & $-24.4$ & A$^{\dagger}$ $\times$ & B \checkmark \\
N3 & \texttt{hf-electra-small} & \Dtwo{} & 13.8 & cuBLAS & S/S & ${+}225.9$ & ${+}405.0$ & $-29.3$ & ${+}382.8$ & A \checkmark & A \checkmark \\
N3 & \texttt{hf-electra-small} & \Dtwo{} & 13.8 & Lt & U/U & $-35.0$ & ${+}18.1$ & $-29.3$ & $-5.2$ & A$^{\dagger}$ & A$^{\dagger}$ \\
N4 & \texttt{hf-albert-base} & split, BF16 & 13.1 & cuBLAS & U/U & ${+}8.4$ & $-0.4$ & $-0.3$ & ${+}0.0$ & A$^{\dagger}$ & A$^{\dagger}$ \\
N4 & \texttt{hf-albert-base} & split, BF16 & 13.1 & Lt & U/U & $-8.0$ & $-0.1$ & $-0.3$ & ${+}0.0$ & A$^{\dagger}$ & A$^{\dagger}$ \\
N4 & \texttt{hf-albert-base} & split, BF16 & 13.8 & cuBLAS & U/U & ${+}1.8$ & ${+}0.0$ & ${+}0.0$ & ${+}0.0$ & A$^{\dagger}$ & A$^{\dagger}$ \\
N4 & \texttt{hf-albert-base} & split, BF16 & 13.8 & Lt & U/U & $-19.0$ & ${+}0.0$ & ${+}0.0$ & ${+}0.0$ & A$^{\dagger}$ & A$^{\dagger}$ \\
N4 & \texttt{hf-bert-base} & split, BF16 & 13.1 & cuBLAS & U/U & $-15.9$ & $-0.1$ & ${+}0.0$ & $-0.0$ & A$^{\dagger}$ & A$^{\dagger}$ \\
N4 & \texttt{hf-bert-base} & split, BF16 & 13.1 & Lt & U/U & $-1.6$ & ${+}0.0$ & ${+}0.0$ & $-0.0$ & A$^{\dagger}$ & A$^{\dagger}$ \\
N4 & \texttt{hf-bert-base} & split, BF16 & 13.8 & cuBLAS & U/U & ${+}1.5$ & ${+}0.0$ & $-0.0$ & $-0.0$ & A$^{\dagger}$ & A$^{\dagger}$ \\
N4 & \texttt{hf-bert-base} & split, BF16 & 13.8 & Lt & U/U & $-5.0$ & ${+}0.0$ & $-0.0$ & ${+}0.0$ & A$^{\dagger}$ & A$^{\dagger}$ \\
N4 & \texttt{hf-vit-base} & split, BF16 & 13.1 & cuBLAS & U/U & ${+}2.0$ & $-0.1$ & $-0.0$ & $-0.1$ & A$^{\dagger}$ & A$^{\dagger}$ \\
N4 & \texttt{hf-vit-base} & split, BF16 & 13.1 & Lt & U/U & $-3.0$ & $-0.4$ & $-0.0$ & $-0.3$ & A$^{\dagger}$ & A$^{\dagger}$ \\
N4 & \texttt{hf-vit-base} & split, BF16 & 13.8 & cuBLAS & F/U & $-8.9$ & $-0.1$ & $-0.0$ & $-0.2$ & A$^{\dagger}$ $\times$ & A$^{\dagger}$ $\times$ \\
N4 & \texttt{hf-vit-base} & split, BF16 & 13.8 & Lt & U/U & $-5.5$ & $-0.0$ & $-0.0$ & ${+}0.0$ & A$^{\dagger}$ & A$^{\dagger}$ \\
N4 & \texttt{timm-vit\_small} & split, BF16 & 13.1 & cuBLAS & U/U & ${+}21.1$ & ${+}0.0$ & ${+}0.0$ & ${+}0.2$ & A$^{\dagger}$ & A$^{\dagger}$ \\
N4 & \texttt{timm-vit\_small} & split, BF16 & 13.1 & Lt & U/U & ${+}26.4$ & $-0.6$ & ${+}0.0$ & ${+}0.0$ & A$^{\dagger}$ & A$^{\dagger}$ \\
N4 & \texttt{timm-vit\_small} & split, BF16 & 13.8 & cuBLAS & U/U & ${+}0.2$ & $-0.0$ & $-0.0$ & ${+}0.0$ & A$^{\dagger}$ & A$^{\dagger}$ \\
N4 & \texttt{timm-vit\_small} & split, BF16 & 13.8 & Lt & U/U & $-1.4$ & ${+}0.0$ & $-0.0$ & $-0.2$ & A$^{\dagger}$ & A$^{\dagger}$ \\
\end{longtable}}

\subsection*{Replication of the 56 Original Cells}
Table~\ref{tab:cells-repl} lists the reruns summarized in Table~\ref{tab:rq2-replication}, together with the eight \Dtwo{} cells of the retrospective sample. Each cell combines the archived run (two captures, except one capture in each of the four \Dtwo{} \emph{Lt} cells) with two fresh process pairs of two captures each. \emph{Arch.}, \emph{Rep.~1} and \emph{Rep.~2} give the whole-step verdict of each run: F faster $B$, S slower $B$, U unresolved, and ! a capture-direction conflict within the same process pair. \emph{F/S/U} counts the single captures by verdict (six per cell, or five for the four \Dtwo{} \emph{Lt} cells). The last three columns give the mean whole-step differences $B-A$ in \micro s, sorted with native \emph{split} cells before \Dtwo{}.

{\scriptsize\setlength{\tabcolsep}{2.6pt}
\begin{longtable}{@{}llllccccrrr@{}}
\caption{Whole-step verdicts and differences of the 56 original cells in the archived run and two fresh process pairs.}\label{tab:cells-repl}\\
\toprule
Model & Kind & Rel. & Backend & Arch. & Rep.~1 & Rep.~2 & F/S/U & Step arch. & Step rep.~1 & Step rep.~2 \\
\midrule
\endfirsthead
\multicolumn{11}{@{}l}{\emph{Table~\ref{tab:cells-repl} continued}}\\
\toprule
Model & Kind & Rel. & Backend & Arch. & Rep.~1 & Rep.~2 & F/S/U & Step arch. & Step rep.~1 & Step rep.~2 \\
\midrule
\endhead
\bottomrule
\endfoot
\texttt{hf-albert-base} & split & 13.1 & cuBLAS & F & F & U & 2/0/4 & $-53.5$ & $-60.5$ & $-64.0$ \\
\texttt{hf-albert-base} & split & 13.1 & Lt & S & S & U & 0/3/3 & ${+}52.1$ & ${+}145.2$ & ${+}33.8$ \\
\texttt{hf-albert-base} & split & 13.8 & cuBLAS & F & F & F & 5/0/1 & $-288.4$ & $-229.7$ & $-273.3$ \\
\texttt{hf-albert-base} & split & 13.8 & Lt & U & U & U & 0/0/6 & $-27.0$ & ${+}7.9$ & $-7.0$ \\
\texttt{hf-bert-base} & split & 13.1 & cuBLAS & F & U & F & 2/0/4 & $-39.4$ & ${+}10.2$ & $-26.7$ \\
\texttt{hf-bert-base} & split & 13.1 & Lt & U & U & S & 0/1/5 & ${+}33.8$ & ${+}47.8$ & $-23.6$ \\
\texttt{hf-bert-base} & split & 13.8 & cuBLAS & F & F & F & 5/0/1 & $-260.9$ & $-223.3$ & $-243.8$ \\
\texttt{hf-bert-base} & split & 13.8 & Lt & U & U & U & 0/0/6 & $-48.3$ & $-7.6$ & $-22.7$ \\
\texttt{hf-distilbert} & split & 13.1 & cuBLAS & U & U & U & 0/0/6 & $-10.4$ & $-6.3$ & $-0.8$ \\
\texttt{hf-distilbert} & split & 13.1 & Lt & S & U & S & 0/2/4 & ${+}9.7$ & ${+}12.0$ & ${+}20.4$ \\
\texttt{hf-distilbert} & split & 13.8 & cuBLAS & F & U & F & 3/0/3 & $-85.4$ & $-180.7$ & $-81.9$ \\
\texttt{hf-distilbert} & split & 13.8 & Lt & U & U & U & 0/0/6 & ${+}1.7$ & $-14.1$ & ${+}3.4$ \\
\texttt{hf-electra-small} & split & 13.1 & cuBLAS & ! & ! & U & 2/2/2 & $-3.1$ & ${+}10.8$ & ${+}15.8$ \\
\texttt{hf-electra-small} & split & 13.1 & Lt & S & U & S & 0/2/4 & ${+}40.9$ & ${+}28.0$ & ${+}33.8$ \\
\texttt{hf-electra-small} & split & 13.8 & cuBLAS & F & F & F & 6/0/0 & $-350.0$ & $-303.4$ & $-293.2$ \\
\texttt{hf-electra-small} & split & 13.8 & Lt & U & U & U & 0/0/6 & ${+}12.6$ & ${+}8.8$ & ${+}13.0$ \\
\texttt{hf-gpt2} & split & 13.1 & cuBLAS & F & F & U & 2/0/4 & $-99.2$ & $-120.8$ & $-68.3$ \\
\texttt{hf-gpt2} & split & 13.1 & Lt & U & U & U & 0/0/6 & ${+}22.0$ & $-3.3$ & ${+}22.8$ \\
\texttt{hf-gpt2} & split & 13.8 & cuBLAS & U & U & U & 0/0/6 & ${+}115.4$ & ${+}2.8$ & $-5.7$ \\
\texttt{hf-gpt2} & split & 13.8 & Lt & U & U & U & 0/0/6 & ${+}19.6$ & ${+}26.5$ & ${+}17.3$ \\
\texttt{hf-roberta-base} & split & 13.1 & cuBLAS & U & F & U & 2/0/4 & $-42.4$ & $-49.1$ & $-53.6$ \\
\texttt{hf-roberta-base} & split & 13.1 & Lt & U & S & S & 0/2/4 & ${+}23.7$ & ${+}35.1$ & ${+}44.7$ \\
\texttt{hf-roberta-base} & split & 13.8 & cuBLAS & F & F & F & 5/0/1 & $-268.2$ & $-232.4$ & $-302.1$ \\
\texttt{hf-roberta-base} & split & 13.8 & Lt & U & U & U & 0/0/6 & $-29.3$ & $-81.6$ & $-20.6$ \\
\texttt{hf-vit-base} & split & 13.1 & cuBLAS & F & F & F & 6/0/0 & $-373.2$ & $-311.2$ & $-354.3$ \\
\texttt{hf-vit-base} & split & 13.1 & Lt & U & U & U & 0/0/6 & $-9.9$ & ${+}9.8$ & $-4.1$ \\
\texttt{hf-vit-base} & split & 13.8 & cuBLAS & F & F & F & 4/0/2 & $-396.7$ & $-320.3$ & $-344.4$ \\
\texttt{hf-vit-base} & split & 13.8 & Lt & U & U & U & 0/0/6 & $-36.7$ & ${+}19.0$ & $-7.7$ \\
\texttt{timm-convnext\_tiny} & split & 13.1 & cuBLAS & U & F & F & 3/0/3 & $-182.4$ & $-163.9$ & $-151.5$ \\
\texttt{timm-convnext\_tiny} & split & 13.1 & Lt & U & U & U & 0/0/6 & $-4.9$ & $-62.0$ & $-0.8$ \\
\texttt{timm-convnext\_tiny} & split & 13.8 & cuBLAS & F & U & U & 1/0/5 & $-36.5$ & $-63.4$ & $-85.1$ \\
\texttt{timm-convnext\_tiny} & split & 13.8 & Lt & U & U & U & 0/0/6 & ${+}2.8$ & ${+}12.1$ & $-13.1$ \\
\texttt{timm-deit\_small} & split & 13.1 & cuBLAS & F & F & F & 5/0/1 & $-209.3$ & $-228.7$ & $-261.2$ \\
\texttt{timm-deit\_small} & split & 13.1 & Lt & U & S & U & 0/1/5 & ${+}11.1$ & ${+}8.7$ & ${+}9.2$ \\
\texttt{timm-deit\_small} & split & 13.8 & cuBLAS & F & F & U & 4/0/2 & $-132.1$ & $-155.3$ & $-237.6$ \\
\texttt{timm-deit\_small} & split & 13.8 & Lt & U & S & U & 0/1/5 & ${+}17.8$ & ${+}19.8$ & ${+}31.6$ \\
\texttt{timm-mixer\_b16\_224} & split & 13.1 & cuBLAS & F & F & U & 4/0/2 & $-129.4$ & $-114.1$ & $-100.8$ \\
\texttt{timm-mixer\_b16\_224} & split & 13.1 & Lt & U & S & U & 0/2/4 & ${+}9.2$ & ${+}38.7$ & ${+}34.1$ \\
\texttt{timm-mixer\_b16\_224} & split & 13.8 & cuBLAS & F & F & F & 5/0/1 & $-191.0$ & $-97.3$ & $-134.9$ \\
\texttt{timm-mixer\_b16\_224} & split & 13.8 & Lt & U & S & U & 0/1/5 & ${+}19.4$ & ${+}28.1$ & ${+}10.9$ \\
\texttt{timm-vit\_small} & split & 13.1 & cuBLAS & F & F & F & 6/0/0 & $-206.1$ & $-229.1$ & $-258.1$ \\
\texttt{timm-vit\_small} & split & 13.1 & Lt & U & U & U & 0/0/6 & ${+}24.0$ & ${+}7.3$ & ${+}5.2$ \\
\texttt{timm-vit\_small} & split & 13.8 & cuBLAS & F & F & F & 5/0/1 & $-132.4$ & $-150.2$ & $-148.9$ \\
\texttt{timm-vit\_small} & split & 13.8 & Lt & U & S & U & 0/1/5 & ${+}10.2$ & ${+}22.7$ & ${+}19.2$ \\
\texttt{timm-vit\_tiny} & split & 13.1 & cuBLAS & ! & U & U & 1/1/4 & $-4.1$ & ${+}11.0$ & $-1.9$ \\
\texttt{timm-vit\_tiny} & split & 13.1 & Lt & U & U & U & 0/0/6 & ${+}29.4$ & $-50.3$ & ${+}15.7$ \\
\texttt{timm-vit\_tiny} & split & 13.8 & cuBLAS & U & F & U & 1/0/5 & ${+}4.2$ & ${+}16.1$ & $-25.7$ \\
\texttt{timm-vit\_tiny} & split & 13.8 & Lt & U & U & U & 0/0/6 & ${+}4.0$ & ${+}24.8$ & ${+}8.7$ \\
\texttt{hf-albert-base} & \Dtwo{} & 13.1 & cuBLAS & S & U & U & 0/1/5 & ${+}124.5$ & ${+}71.3$ & ${+}37.3$ \\
\texttt{hf-albert-base} & \Dtwo{} & 13.1 & Lt & U & U & U & 0/0/5 & ${+}1.6$ & $-19.9$ & $-57.3$ \\
\texttt{hf-albert-base} & \Dtwo{} & 13.8 & cuBLAS & S & S & S & 0/3/3 & ${+}261.2$ & ${+}173.7$ & ${+}253.8$ \\
\texttt{hf-albert-base} & \Dtwo{} & 13.8 & Lt & U & U & U & 0/0/5 & ${+}14.1$ & $-50.3$ & $-24.6$ \\
\texttt{timm-vit\_tiny} & \Dtwo{}, inf. & 13.1 & cuBLAS & F & F & F & 6/0/0 & $-18.5$ & $-31.4$ & $-31.2$ \\
\texttt{timm-vit\_tiny} & \Dtwo{}, inf. & 13.1 & Lt & F & F & F & 5/0/0 & $-35.1$ & $-31.5$ & $-30.7$ \\
\texttt{timm-vit\_tiny} & \Dtwo{}, inf. & 13.8 & cuBLAS & F & F & F & 5/0/1 & $-15.5$ & $-25.5$ & $-27.3$ \\
\texttt{timm-vit\_tiny} & \Dtwo{}, inf. & 13.8 & Lt & F & F & F & 5/0/0 & $-44.9$ & $-25.2$ & $-28.3$ \\
\end{longtable}}

\subsection*{Probe Cost per Model and Release}
Table~\ref{tab:cells-cost} gives the wall-clock times behind Table~\ref{tab:probe-cost} for each of the 43 prospective model--release pairs, in seconds; each row covers both backends. \emph{Whole step} is the two-process retest with compilation, \emph{Record} the recording of both programs' calls, done once per workload and reused for its other releases, and \emph{Build} the construction of the replay probes. The last three columns time library-only, joint and summed replay. Rows are rounded as archived, so the whole-step column sums to 3,786.4\,s, while summing before rounding gives 3,786.7\,s.

{\scriptsize\setlength{\tabcolsep}{2.6pt}
\begin{longtable}{@{}llllrrrrrr@{}}
\caption{Wall-clock seconds per prospective model--release pair, both backends included.}\label{tab:cells-cost}\\
\toprule
Set & Model & Kind & Rel. & Whole step & Record & Build & Lib. & Joint & Summed \\
\midrule
\endfirsthead
\multicolumn{10}{@{}l}{\emph{Table~\ref{tab:cells-cost} continued}}\\
\toprule
Set & Model & Kind & Rel. & Whole step & Record & Build & Lib. & Joint & Summed \\
\midrule
\endhead
\bottomrule
\endfoot
N1 & \texttt{hf-albert-base} & \Dtwo{} & 13.4 & 123.9 & 37.0 & 0.43 & 2.25 & 2.41 & 3.05 \\
N1 & \texttt{timm-vit\_tiny} & \Dtwo{}, inf. & 13.4 & 39.8 & 13.3 & 0.04 & 0.75 & 0.98 & 1.04 \\
N1 & \texttt{hf-albert-base} & split & 13.4 & 119.2 & 41.5 & 0.01 & 3.87 & 3.96 & 4.06 \\
N1 & \texttt{hf-bert-base} & split & 13.4 & 109.8 & 29.4 & 0.01 & 3.84 & 3.93 & 4.00 \\
N1 & \texttt{hf-distilbert} & split & 13.4 & 72.8 & 19.1 & 0.00 & 1.62 & 1.66 & 1.68 \\
N1 & \texttt{hf-electra-small} & split & 13.4 & 84.8 & 31.8 & 0.01 & 1.07 & 1.11 & 1.23 \\
N1 & \texttt{hf-gpt2} & split & 13.4 & 112.3 & 32.5 & 0.01 & 2.64 & 2.73 & 2.78 \\
N1 & \texttt{hf-roberta-base} & split & 13.4 & 113.6 & 30.6 & 0.00 & 3.83 & 3.92 & 3.91 \\
N1 & \texttt{hf-vit-base} & split & 13.4 & 130.5 & 32.3 & 0.01 & 6.40 & 6.52 & 6.59 \\
N1 & \texttt{timm-convnext\_tiny} & split & 13.4 & 265.6 & 75.7 & 0.07 & 3.58 & 3.81 & 4.39 \\
N1 & \texttt{timm-deit\_small} & split & 13.4 & 83.6 & 23.1 & 0.01 & 2.66 & 2.73 & 2.83 \\
N1 & \texttt{timm-mixer\_b16\_224} & split & 13.4 & 146.6 & 40.5 & 0.04 & 2.81 & 2.90 & 3.31 \\
N1 & \texttt{timm-vit\_small} & split & 13.4 & 83.2 & 23.1 & 0.00 & 2.69 & 2.73 & 2.77 \\
N1 & \texttt{timm-vit\_tiny} & split & 13.4 & 73.6 & 22.4 & 0.01 & 1.11 & 1.19 & 1.28 \\
N2 & \texttt{timm-deit\_small} & split, inf. & 13.1 & 51.4 & 13.4 & 0.49 & 1.47 & 1.48 & 2.11 \\
N2 & \texttt{timm-deit\_small} & split, inf. & 13.4 & 46.4 & (reused) & 0.25 & 1.47 & 1.50 & 2.11 \\
N2 & \texttt{timm-deit\_small} & split, inf. & 13.8 & 50.7 & (reused) & 0.42 & 1.42 & 1.43 & 2.07 \\
N2 & \texttt{timm-vit\_small} & split, inf. & 13.1 & 47.0 & 13.4 & 0.00 & 1.45 & 1.48 & 1.51 \\
N2 & \texttt{timm-vit\_small} & split, inf. & 13.4 & 46.9 & (reused) & 0.00 & 1.46 & 1.48 & 1.52 \\
N2 & \texttt{timm-vit\_small} & split, inf. & 13.8 & 47.4 & (reused) & 0.00 & 1.43 & 1.44 & 1.48 \\
N2 & \texttt{timm-vit\_tiny} & split, inf. & 13.1 & 39.5 & 13.1 & 0.17 & 0.81 & 0.80 & 0.97 \\
N2 & \texttt{timm-vit\_tiny} & split, inf. & 13.4 & 39.5 & (reused) & 0.01 & 0.82 & 0.82 & 1.00 \\
N2 & \texttt{timm-vit\_tiny} & split, inf. & 13.8 & 41.6 & (reused) & 0.01 & 0.82 & 0.84 & 0.99 \\
N3 & \texttt{hf-bert-base} & \Dtwo{} & 13.1 & 108.9 & 29.7 & 0.23 & 2.17 & 2.35 & 2.80 \\
N3 & \texttt{hf-bert-base} & \Dtwo{} & 13.4 & 110.6 & (reused) & 0.25 & 2.25 & 2.40 & 2.93 \\
N3 & \texttt{hf-bert-base} & \Dtwo{} & 13.8 & 109.8 & (reused) & 0.27 & 2.49 & 2.64 & 3.17 \\
N3 & \texttt{timm-deit\_small} & \Dtwo{}, inf. & 13.1 & 47.2 & 13.6 & 0.97 & 1.40 & 1.69 & 1.74 \\
N3 & \texttt{timm-deit\_small} & \Dtwo{}, inf. & 13.4 & 47.7 & (reused) & 0.05 & 1.44 & 1.76 & 1.81 \\
N3 & \texttt{timm-deit\_small} & \Dtwo{}, inf. & 13.8 & 47.2 & (reused) & 0.04 & 1.41 & 1.72 & 1.77 \\
N3 & \texttt{hf-distilbert} & \Dtwo{} & 13.1 & 72.0 & 19.9 & 0.13 & 0.75 & 0.86 & 0.91 \\
N3 & \texttt{hf-distilbert} & \Dtwo{} & 13.4 & 70.1 & (reused) & 0.01 & 0.83 & 0.94 & 1.00 \\
N3 & \texttt{hf-distilbert} & \Dtwo{} & 13.8 & 70.3 & (reused) & 0.01 & 0.91 & 1.01 & 1.07 \\
N3 & \texttt{hf-electra-small} & \Dtwo{} & 13.1 & 80.6 & 31.4 & 0.34 & 0.62 & 0.74 & 0.79 \\
N3 & \texttt{hf-electra-small} & \Dtwo{} & 13.4 & 82.7 & (reused) & 0.02 & 0.61 & 0.77 & 0.76 \\
N3 & \texttt{hf-electra-small} & \Dtwo{} & 13.8 & 85.0 & (reused) & 0.02 & 1.34 & 1.48 & 1.49 \\
N4 & \texttt{hf-albert-base} & split, BF16 & 13.1 & 119.0 & 42.0 & 0.05 & 0.09 & 0.09 & 0.14 \\
N4 & \texttt{hf-albert-base} & split, BF16 & 13.8 & 113.6 & (reused) & 0.04 & 0.07 & 0.08 & 0.10 \\
N4 & \texttt{hf-bert-base} & split, BF16 & 13.1 & 116.7 & 36.9 & 0.00 & 0.07 & 0.08 & 0.10 \\
N4 & \texttt{hf-bert-base} & split, BF16 & 13.8 & 105.7 & (reused) & 0.00 & 0.08 & 0.07 & 0.11 \\
N4 & \texttt{hf-vit-base} & split, BF16 & 13.1 & 124.0 & 40.3 & 0.00 & 0.10 & 0.10 & 0.14 \\
N4 & \texttt{hf-vit-base} & split, BF16 & 13.8 & 121.6 & (reused) & 0.00 & 0.09 & 0.07 & 0.13 \\
N4 & \texttt{timm-vit\_small} & split, BF16 & 13.1 & 93.4 & 29.5 & 0.00 & 0.08 & 0.07 & 0.11 \\
N4 & \texttt{timm-vit\_small} & split, BF16 & 13.8 & 90.6 & (reused) & 0.00 & 0.08 & 0.07 & 0.11 \\
\end{longtable}}

\subsection*{ALBERT Bias-Add Sites at Batch Sizes 1 and 32}
Table~\ref{tab:albert-sites} groups the 73 bias-add sites of ALBERT by operand shape for the native-pass override, from the post hoc census of Section~\ref{sec:rq2}. Sites already split by Inductor are not changed by the override. At batch~32 the $768{\times}768$ projections all split natively, so the override reaches only the feed-forward input and the embedding projection.

\begin{table}[!ht]
\centering\small
\caption{ALBERT bias-add sites by batch size, operand shape and downstream users.}
\label{tab:albert-sites}
\begin{tabular}{@{}rllll@{}}\toprule
Batch & Sites & Product & Users & Count \\ \midrule
1 & flipped by the override & $128{\times}768$ by $768{\times}3072$ & \texttt{reshape, output} & 12 \\
1 & flipped by the override & $128{\times}768$ by $768{\times}768$ & \texttt{reshape} & 36 \\
1 & flipped by the override & $128{\times}128$ by $128{\times}768$ & \texttt{reshape} & 1 \\
1 & split natively by Inductor & $128{\times}3072$ by $3072{\times}768$ & \texttt{reshape} & 12 \\
1 & split natively by Inductor & $128{\times}768$ by $768{\times}768$ & \texttt{reshape} & 12 \\
32 & flipped by the override & $4096{\times}768$ by $768{\times}3072$ & \texttt{reshape, output} & 12 \\
32 & flipped by the override & $4096{\times}128$ by $128{\times}768$ & \texttt{reshape} & 1 \\
32 & split natively by Inductor & $4096{\times}3072$ by $3072{\times}768$ & \texttt{reshape} & 12 \\
32 & split natively by Inductor & $4096{\times}768$ by $768{\times}768$ & \texttt{reshape} & 48 \\
\bottomrule\end{tabular}
\end{table}